\documentclass[twocolumn,astrosymb]{aastex701}

\usepackage{subfigure}
\usepackage{amsmath}
\usepackage{booktabs} 

\begin{document}

\title{The Electromagnetic Life and Death of Ultra-Short-Period Planets}

\author[orcid=0000-0002-2870-6940,gname=Vincent,sname=Savignac]{Vincent Savignac}
\affiliation{University of California San Diego, Department of Astronomy \& Astrophysics}
\email[show]{vsavignac@ucsd.edu}  

\author[orcid=0000-0002-1228-9820,gname=Eve,sname=J. Lee]{Eve J. Lee}
\affiliation{University of California San Diego, Department of Astronomy \& Astrophysics}
\email{evelee@ucsd.edu}

\begin{abstract}

Ultra-short-period planets (USPs) experience some of the most extreme interactions with their host star. Although magnetic star-planet interactions are expected to be the dominant process shaping the evolution and survival of Earth and sub-Earth mass USPs, the long-term behavior of planets magnetically coupled to their host star remains poorly understood. We investigate the combined orbital and thermal evolution of USPs subject to magnetic drag and Joule dissipation by coupling an interior thermal evolution model of rocky planets to orbital decay calculations. Building upon modern equations of state to compute the interior planetary cooling, we resolve the temperature and electrical conductivity profiles of Joule heated planets over Gyrs. 
We find that strong magnetic coupling occurs for planets orbiting stars with mass $\gtrsim$0.55$M_\odot$ and initial surface magnetic field strengths $\gtrsim$100 G. In these systems, Joule heating drives planets towards a long-term equilibrium with temperatures of $\sim$1200 K and electrical conductivities of $\sim$10$^{-3}$ S/m. 
Although the net heating delivered is insufficient to destroy Earth-mass USPs outright, the associated thermal stress applied on the solid nightside surface can generate large-scale fractures, potentially enabling detectable volatile release and ejection of silicate material from the surface, with potential implications on catastrophically disintegrating planets, dipper stars, and exozodiacal dust.

\end{abstract}



\section{Introduction} 
\label{sec:introduction}

Ultra-short-period planets (USPs) are prime examples of planetary evolution and survival in extreme conditions.
Defined as planets with orbital periods of $\lesssim$1 day, they represent a relatively rare sub-population of exoplanets, occurring around $\approx$0.5-1.0\% of FGK stars and (1.1$\pm$0.4)\% of M dwarfs \citep{Sanchis-Ojeda_2014,Dattilo_2023}.
The vast majority of known USPs are small rocky planets residing below the radius valley, with radii $\lesssim 1.6-2.0$ $R_\oplus$ \citep{Adams_2021}. Their inferred bulk compositions are broadly consistent with Earth-like interiors, comprising of an iron core that accounts for $\approx$33$\%$ of the planetary mass and a silicate mantle making up the remaining $\approx$67\% \citep{Dai_2021,Guenther_2024}.
Permanent dayside surface temperatures ($\gtrsim 1000-2000 {\rm K}$) can often exceed the melting temperature of common silicates \citep{Nishizawa_2020} and sustain surface magma oceans on these ``lava worlds". 

Owing to their extreme proximity to their host stars, USPs are expected to undergo strong star-planet interactions and therefore provide ideal laboratories for studying these processes.
These planets receive stellar irradiation that are orders of magnitude stronger than that of the Earth, and any initial H/He-dominated envelope is expected to be removed through photoevaporation \citep{Owen_2019}. Tidal interactions likewise play a major role in the evolution of USPs. 
Tides raised on the planets rapidly synchronize their rotation with their orbit, yielding tidal-locking timescales orders of magnitude shorter than typical system ages \citep{Barnes_2017}. 
The same planetary tides efficiently damp orbital eccentricities, 
so that even if secular interactions delivered USPs to their present orbits \citep[e.g.,][]{Pu_2019},
most are expected to reside on nearly circular trajectories. In contrast, tides raised on the host star can extract angular momentum and drive long-term orbital decay, contributing to the inward migration of close-in planets \citep[e.g.,][]{Lee_2017}. Although magnetic star–planet interactions are also expected to shape the evolution of close-in planets \citep[e.g.,][]{Laine_2012,Lai_2012,Lee_2025}, they remain comparatively less explored and observationally unconstrained.

Young stars can host surface magnetic fields ranging from tens to thousands of G \citep[see Figure 2 of][]{See_2019}, driven by convective dynamos in their interiors and decaying with stellar spin-down \citep{Shulyak_2019}.  
As a result, magnetic interactions are expected to be particularly important in the first few hundred Myr of the evolution of USPs, which feel local field strengths of $\sim$1-10 G, $\sim$10$\times$ greater than the Earth's intrinsic magnetic field strength \citep{Soderlund_2025}.
However, directly observing magnetic interactions between rocky planets and their host stars remains challenging, with only recent evidence for star-planet magnetic coupling for rocky planets emerging from observations of the Proxima system \citep{Osorio_2026}.

In the absence of strong observational constraints, considerable theoretical effort has been devoted to understanding the role of magnetic coupling in shaping the evolution of close-in terrestrial planets. Early studies by \citet{Laine_2012} and \citet{Lai_2012} showed that the interaction between the orbiting planet and the stellar magnetic fields can transfer both angular momentum and energy between a close-in super-Earth and its host star, analogously to the behavior of the Jupiter-Io system \citep{Goldreich_1969}.  Global magnetohydrodynamic (MHD) simulations by \citet{Strugarek_2014,Strugarek_2015} later demonstrated that magnetic coupling can self-consistently arise in the presence of stellar winds.
Further numerical work by \citet{Corso_2026} detailed the plasma-mediated drag force on an unmagnetized conducting sphere, finding that the rate of drag is similar to that reported in previous work with minor corrections arising from slow magnetosonic waves.

Regarding orbital evolution, \citet{Ahuir_2021} coupled the effect of tidal and magnetic orbital decay and showed that magnetic torques can dominate the migration of low-mass rocky planets, particularly around young stars with strong magnetic fields, whereas more massive planets migrate via tidal orbital decay. 
The loss of orbital energy through magnetic drag is accompanied by Joule dissipation within the planetary interior, and \citet{Bromley_2019} argued that Joule heating can play a large role on the evolution of asteroids, planetesimals and small rocky planets around magnetic main-sequence stars.

More recently, \citet{Lee_2025} showed that magnetic drag can explain an apparent ``rocky planet desert" observed in the demographics of sub-Earths ($\lesssim 1M_\oplus$) with periods $\lesssim$3 day \citep[see Figure 6 of][for a completeness-corrected display of this sub-Earth desert]{Dattilo_2023}, by driving low-mass planets into their Roche limit and ultimately disrupting them. Because tidal orbital decay becomes increasingly inefficient at low planetary masses, magnetic drag may represent the dominant destruction mechanism for sub-Earth USPs. 
\citet{De_Colle_2025} similarly explored the torques from magnetic drag across a range of stellar and planetary parameters self-consistently with idealized MHD simulations. They retrieved a dearth of small rocky planets at ultra-short periods in the same region of the parameter space as calculated by \citet{Lee_2025}.

\citet{Lee_2025} further argued that the associated Joule heating can be intense enough to drive the disintegration of rocky planets, potentially sourcing the growing population of catastrophically disintegrating planets \citep{Rappaport_2012,Rappaport_2014,Sanchis-Ojeda_2015, Hon_2025}. However, assessing the validity of this hypothesis requires a self-consistent treatment of the orbital and interior thermal evolution of a Joule heated USP, including the coupled impacts of cooling, temperature- and pressure-dependent electrical conductivity, and non-uniform energy deposition throughout the interior. 
Previous work in this direction includes \citet{Kislyakova_2017}, who investigated how induction heating in TRAPPIST-1 planets can drive mantle melting and volcanism but did not self-consistently couple the orbital and interior thermal evolution of the system.
Despite the potential importance of Joule heating, most studies to date of interior thermal evolution of close-in rocky planets have focused on tidal heating \citep[e.g.,][]{Farhat_2026} or on whether rocky planets can host dynamos \citep[e.g.][]{Zhang_2022, Schaeffer_2025}, but not on their response to external magnetic forcing from the host star.  

The present paper aims to provide the most comprehensive assessment to date of the effects of magnetic drag and Joule heating on the long-term evolution of USPs, and is organized as follows. In Section \ref{sec:methods}, we develop a semi-analytic framework to study the coupled orbital and interior thermal evolution of USPs embedded in the magnetic field of their hosts. In Section \ref{sec:results}, we resolve the long-term evolution of Earth-mass USPs and describe how Joule heating can drive large-scale fractures of their nightside mantle. Lastly, we explore in Section \ref{sec:Discussion} the impact of complementary heating sources and the consequences of large-scale fractures on the disintegration of USPs and on their orbital dynamics.

\section{Methods} \label{sec:methods}

In this section, we build a unified framework to study the magnetic drag experienced by low-mass USPs, the Joule heating delivered to the interior, and interior thermal evolution.
We first introduce in Section \ref{subsec:Magnetic_drag} an analytical framework to describe the star-planet magnetic interactions. In Section \ref{subsec:Interior_modeling}, we then develop a 1D thermal evolution model which incorporates Joule heating and tracks its impact over system ages. Lastly, in Section \ref{subsec:EOS}, we adopt and build upon interior equation of state models from literature to accurately resolve the planetary thermal evolution.

\subsection{Magnetic Drag and Joule Heating} \label{subsec:Magnetic_drag}
 
\begin{figure*}[t]
\subfigure[]{\includegraphics[width=8cm]{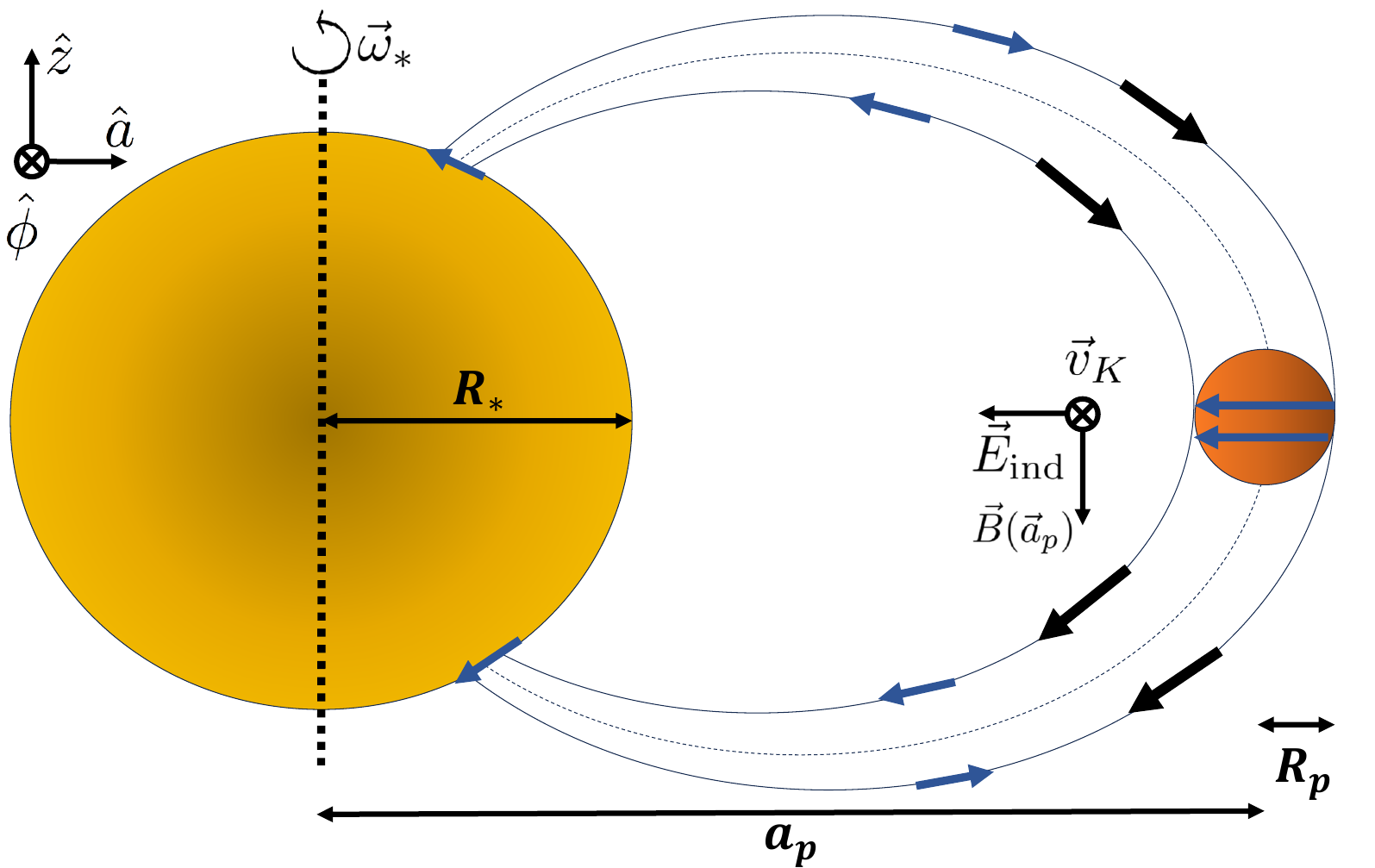} \label{subfig:wing_diagram}}
\subfigure[]{\includegraphics[width=3cm]{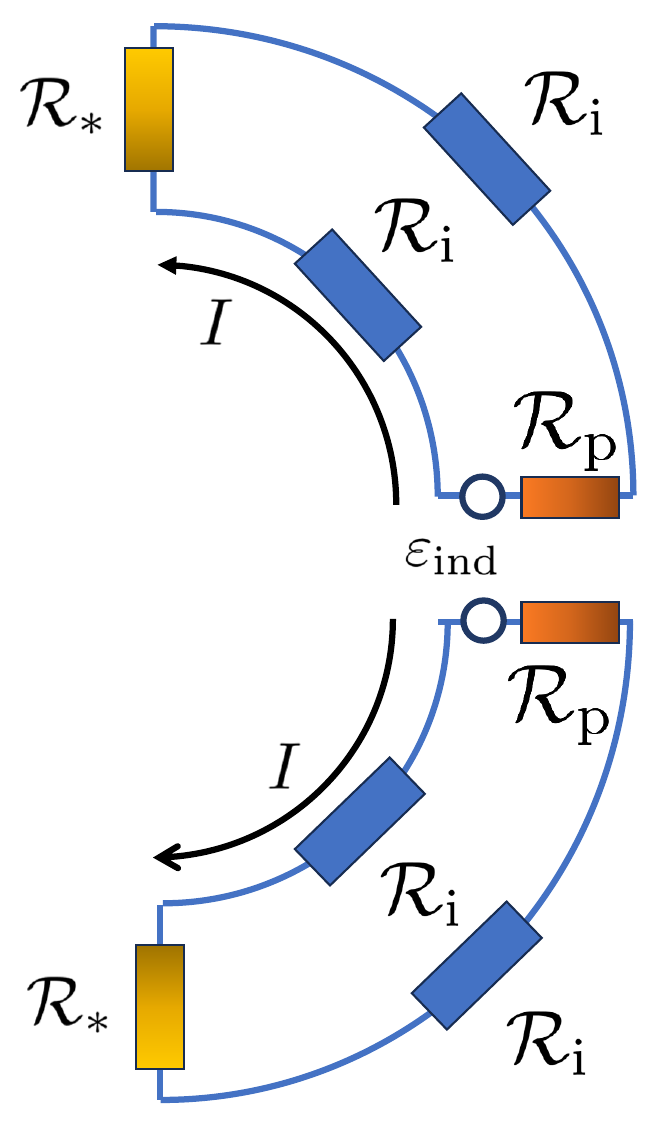}\label{subfig:circuit_diagram}}
\subfigure[]{\includegraphics[width=5.5cm]{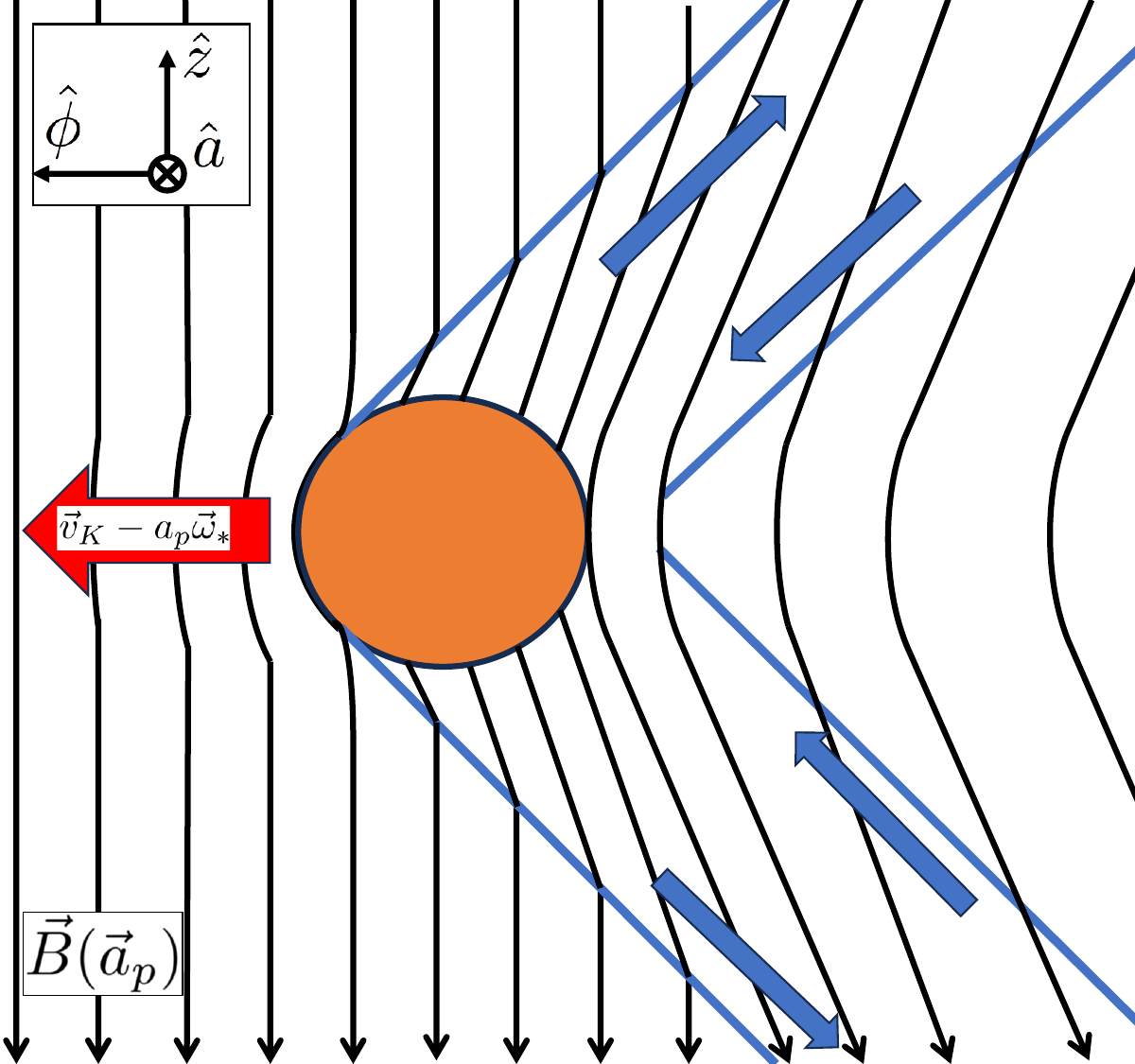}\label{subfig:magnetic_drag}}
\caption{Magnetic star-planet interactions. (a) Star-planet configuration, adapted from Figure 1 of \citet{Laine_2012}. A star (yellow) of radius $R_*$ and surface magnetic field $B_*$ is initialized with a rotation period $\vec{\omega}_*$ and a dipolar magnetic field of moment $\vec{m}_* = B_* R_*^3 \hat{z}$ (black curves and arrows). A planet of radius $R_p$ (orange) orbits the star with semi-major axis $a_p$ and Keplerian velocity $\vec{v}_K$. The planet perturbs (blue arrows) the local stellar field lines $\vec{B}(\vec{a}_p)$, which induces an electric field $\vec{E}_{\rm ind}$ in the planetary interior
and drives Alfvén waves propagating at speed $\vec{v}_A$.
(b) Corresponding closed current loop in sub-Alfvénic systems
(i.e. $v_K<v_A$). 
An induced EMF $\varepsilon_{\rm ind}$ sustains a current $I$ flowing through the stellar envelope, the planet and background stellar wind ions (blue), with electric resistance $\mathcal{R}_*$, $\mathcal{R}_p$ and $\mathcal{R}_i$, respectively. (c) Magnetic drag mechanism, as seen from the co-rotating frame of the stellar field lines. The planet's relative motion (red arrow) tugs the stellar field lines (black). Angular momentum is transferred between the planet's orbit and the stellar spin through the field lines. For super-Alfvénic cases
(i.e. $v_K>v_A$),
the planet's angular momentum is dissipated through the Alfvén wings (blue).
}

\label{fig:star_planet_interactions}
\end{figure*}

We consider a planet of mass $M_p$ and radius $R_p$, orbiting a host star of mass $M_*$,radius 
$R_*$,
spin $\omega_*$ and average surface magnetic field intensity $B_*$. 
We adopt the empirical mass-radius scaling $R_*\propto M_*^{0.8}$ for solar-mass and lower-mass main-sequence stars \citep{Demircan_1991}.
The planet is initialized on an orbit of period $P_p$, orbital angular frequency $\Omega_p \equiv 2\pi/P_p$ and orbital separation $a_p = (G M_* P_p^2/4\pi^2)^{1/3}$. The physical setup investigated in this section is shown in Figure \ref{subfig:wing_diagram}.

A star's magnetic field is well modeled as a dipolar field of moment $B_* R_*^3$, where we use the Gaussian unit system.\footnote{Some active stars display significant multi-polar fields \citep[e.g., see Table 8 of ][]{Donati_2008}, which could introduce obliquity in the setup of Figure \ref{fig:star_planet_interactions}. We refrain from considering this more geometrically complex case in this study, especially since the dipolar term dominates at distances.}
For simplicity, we assume parallel alignment between the stellar spin axis, the stellar magnetic moment, and the orbital angular momentum axis of the planet.
Working with cylindrical coordinates ($\hat{a}$, $\hat{\phi}$, $\hat{z}$), the planet at separation $a_p \gg R_*$ thus experiences a stellar field of 
\begin{equation}
    \label{eq:B_p}
    \vec{B} (\vec{a}_p) =  -B_*\Big( \frac{R_*}{a_p} \Big)^3  \hat{z},
\end{equation}
with the vertical axis $\hat{z}$ chosen to be aligned with the stellar magnetic moment.

Orbiting at Keplerian velocity $v_K \equiv a_p \Omega_p$, the planet distorts the stellar field lines and experiences an induced motional electric field through its interior. By Faraday's law, an induced electromotive force (EMF)
\begin{equation}
    \label{eq:eps_ind}
    \varepsilon_{\rm ind} \equiv 2 B(\vec{a}_p) R_p\frac{a_p\mid \Omega_p -\omega_*\mid}{c}    
\end{equation}
is exerted on free charges within the planet, directly proportional to the relative motion between the planet and the stellar field lines. 

For planets possessing substantial atmospheres and intrinsic magnetic fields, a significant fraction of this force may be applied in the planetary magnetosphere and upper atmosphere rather than in the interior \citep[e.g.,][]{Cohen_2024}. However, at Earth masses and smaller, the primordial atmosphere would be negligibly small \citep{Lee_2015,Lee_2021,Lee_2022}, expected to be completely stripped by photoevaporation \citep[e.g.,][]{Owen_2019}, and whether these planets generate intrinsic magnetic fields remains unknown. We further consider potential secondary atmospheres as a consequence of geologic activity (whether tidally or magnetically driven) rather than the initial condition of the evolutionary calculation we perform.
Consequently, we begin our investigation of planetary Joule heating by assuming that the planets considered in this work possess neither substantial atmospheres nor intrinsic planetary fields. The stellar-field-induced EMF of Equation (\ref{eq:eps_ind}) is therefore directly coupled to the planetary interior.\footnote{For the case of Earth and sub-Earth mass USPs around $B_*\sim$10-1000 G stars, the surface strength of a potential intrinsic planetary field ought to be on the order of $\sim$1-10 G to significantly modify the interaction with the local stellar field intensity $B(\vec{a}_p)$, stronger than the surface field strength of any rocky object in the Solar system \citep{Soderlund_2025}. If such a strong intrinsic field were present, it could deflect the stellar magnetic field around the planet, analogous to Mercury's interaction with the solar magnetic field \citep[e.g.,][]{Jia_2015}. } 

The localized distortion of the external stellar magnetic field by the planet drives Alfvén waves through background stellar wind ions. The magnetic perturbations propagate at characteristic Alfvén velocity
\begin{equation}
    \vec{v}_{A} \equiv \frac{\vec{B}(\vec{a}_p)}{\sqrt{4\pi \rho_i}},
\end{equation}
where 
\begin{equation}
    \rho_i \equiv \frac{\dot{M}_w}{4\pi a_p^2 v_w}
\end{equation} 
is the density of the stellar wind ions, with velocity $v_w$ and stellar mass ejection rate $\dot{M}_w$. 
A typical value of $v_w=100 {\rm \ km \ s^{-1}}$ is taken from the hydrodynamic wind models of \citet{Johnstone_2015a}, well-representing their reported wind speeds at periods of $\sim$1 day (see their Figure 6). As for $\dot{M}_w$, we use best-fit values of $\dot{M}_w = 37 \dot{M}_\odot \Big( \frac{M_*}{M_\odot} \Big)^{1.3}$ retrieved by the follow-up study of \citet{Johnstone_2015b}, where $\dot{M}_\odot = 2\times 10^{-14} M_\odot / {\rm yr}$.\footnote{These mass loss rates correspond to best-fit saturated values for fast rotators. In reality, precise considerations of the stellar wind are complicated by the decay of $\dot{M}_w$ with stellar spins. Even more so, the time evolution of $\rho_i$ and $v_w$ is degenerate and unresolved, requiring better observational constraints. We limit our calculations to the use of simple stellar wind parameters.} 

Alfvén waves are carriers of electromagnetic information, transmitting the planet's induced potential difference along field lines towards the star. If this information is carried back and forth faster than the planet's motion, two stable closed electrical circuits are sustained (for the northern and southern hemispheres), as pictured in Figure \ref{subfig:circuit_diagram}.
The circuits are composed of the stellar envelope, the planetary interior and the background stellar wind ions, with resistances of $\mathcal{R}_*$, $\mathcal{R}_p$ and $\mathcal{R}_{\rm i}$, respectively.
The sustenance of closed DC electrical circuits from the planet to the star requires the magnetic disturbance to be sub-Alfvénic (i.e. $v_K<v_A$). Otherwise, the star-planet interaction breaks the field lines and no magnetic coupling is achieved between the two bodies. 

The relative angular velocity offset between the planet's orbit and the stellar spin leads to star-planet angular momentum exchanges, and the corresponding torque drives the synchronization of the two motions.
Rotation periods of $\gtrsim$10 day are representative of moderately active field stars and many middle-aged M-dwarfs \citep{Popinchalk_2021}.\footnote{This assumption fails for fast rotators, which can have periods $\sim$1.0 day. In such a scenario, magnetic drag would be weak, if not nonexistent, with little to no relative motion between USPs and stellar field lines. In the extreme limit of $\omega_* > \Omega_p$, angular momentum would be delivered to the planet until outward migration converges to $\omega_* = \Omega_p$ orbits.} Consequently, USPs with $\Omega_p > \omega_*$ experience magnetic drag, with their orbital energy dissipated as Joule heating through each circuit component.\footnote{Magnetic drag also takes place in super-Alfvénic star-planet systems. The perturbation is simply swept downstream and dissipated instead of forming organized current-carrying loops between the objects. However, Joule heating of the planetary interior does not take place in super-Alfvénic regimes where the induced magnetic field dominates the local stellar field and the star-planet current loop is broken.} Figure \ref{subfig:magnetic_drag} displays the interactions between the planet and the magnetic field lines, in the co-rotating frame of the star.

By Ohm's Law, the two circuits with total resistance $\mathcal{R}_{\rm tot}$ dissipate a total power 

\begin{equation}
    \mathcal{P}_{\rm tot} \equiv \frac{2 \varepsilon_{\rm ind}^2}{\mathcal{R}_{\rm tot}} = \frac{8B^2(\vec{a}_p) R_p^2 a_p^2\mid \Omega_p -\omega_*\mid^2} {\mathcal{R}_{\rm tot}c^2},
\end{equation}
or for USPs orbiting slow to moderate rotators $(\Omega_p \gg \omega_*)$:
\begin{equation}
\label{eq:P_tot_formula}
    \mathcal{P}_{\rm tot} \approx  \frac{8B^2(\vec{a}_p) R_p^2} {\mathcal{R}_{\rm tot}} \Big( \frac{v_K}{c} \Big)^2.
\end{equation}
The conversion of orbital energy into dissipation within the induced current circuit yields
\begin{equation}
    \mathcal{P}_{\rm tot} = -\frac{G M_* M_p}{2 a_p^2} \dot{a}_p,
\end{equation}
and the ensuing orbital decay rate $\dot{a}_p$ is given by 
\begin{equation}
    \label{eq:migration_rate}
  \dot{a}_p  \approx - \frac{16 B_*^2 R_*^6R_p^2}{c^2 a_p^5  M_p {\mathcal{R}_{\rm tot}}}.
\end{equation}
As done by \citet{Lee_2025}, we account for the decay of the magnetic field strength with stellar spin-down \citep{Vidotto_2014}, using the semi-empirical law:
\begin{equation}
    \label{eq:B_star}
    B_*(t) = \begin{cases} 
  B_{\rm *0},&  t < 100 {\rm \ Myr}, \\ 
  B_{\rm *0} \Big( \frac{t}{100 {\rm \ Myr}} \Big)^{-0.6} , & t \geq 100 {\rm \ Myr},
\end{cases}
\end{equation}
where $B_{\rm *0}$ is the initial field strength sustained over an initial $\sim$100 Myr saturation phase.
We further seek to constrain the power $\mathcal{P}_{\rm p}$ dissipated as Joule heating through the planet in sub-Alfvénic systems, which scales linearly with resistance
\begin{equation}
\label{eq:Planetary_Joule_heating}
    \mathcal{P}_{\rm p} = \mathcal{P}_{\rm tot}\frac{\mathcal{R}_{\rm p}}{\mathcal{R}_{\rm tot}}.
\end{equation}
Carefully evaluating the ratio $\mathcal{R}_p/\mathcal{R}_{\rm tot} \leq 1$ is therefore critical to quantify $\mathcal{P}_{\rm p}$.

For the case of a super-Earth orbiting a young T Tauri star with an orbital period of 3 days, \citet{Laine_2012} evaluate the resistance of each circuit component. Assuming a planetary electrical conductivity of $\gtrsim$10 S/m, they report $\mathcal{R}_{\rm p} /\mathcal{R}_{\rm *}$$\lesssim$8.1$\times$$10^{-3}$ and $\mathcal{R}_{\rm i}/\mathcal{R}_{\rm *}$$\sim$5.3$\times$$10^{-4}$, with the stellar contribution vastly dominating the circuit resistance. Based on these results, \citet{Lee_2025} set $\mathcal{R}_{\rm tot} = \mathcal{R}_{\rm *}$ and adopt a fixed value of $\mathcal{R}_{\rm p} /\mathcal{R}_{\rm *} = 4 \times 10^{-3}$ in their estimation of the Joule heating rate. We do not fix $\mathcal{R}_{\rm p} /\mathcal{R}_{\rm *}$ as we intend to resolve the spatial profile of planetary resistivity in our simulations and compute $\mathcal{R}_{\rm p}$. 
As for the star, \citet{Laine_2012} carefully treat the Alfvén waves penetrating and traversing the stellar envelope, expressing its resistance as
\begin{equation}
    \label{eq:R_star}
    \mathcal{R}_{\rm *} = \frac{1}{2 \Sigma_*s},
\end{equation}
where $\Sigma_*$ is the conductance of the stellar envelope and $s \equiv \sqrt{1 - \frac{R_*}{a_p}}$ is a geometrical correction accounting for the convergence of the dipole field lines near the star.
We do not attempt to precisely evaluate $\Sigma_*$ as the focus of this work is on the conductivity profile of the planet, but guide the interested reader to the more detailed considerations of 
\citet{Laine_2012}.

We instead consider the estimated circuit electrical conductance following \citet{Lee_2025},
\begin{equation}
    \label{eq:Alfven_conductance}
    \Sigma_{\rm tot} \sim \frac{c^2}{4\pi v_A},
\end{equation}
which follows from Maxwell's equations.
We first compute $\mathcal{R}_{\rm tot}$ by setting $\Sigma_{\rm tot} = \Sigma_{\rm *}$ in Equation (\ref{eq:R_star}) and then check a posteriori if $\mathcal{R}_{\rm tot} > \mathcal{R}_{\rm p}$.\footnote{We further verify the assumption of negligible stellar wind ion resistance by estimating the ion conductivity $\sigma_i \sim (2k_BT_i)^{3/2}/(\pi e^2 m_e^{1/2})\sim$3800 S/m, where $k_B$ is the Boltzmann constant, $T_i$$\sim $10$^4$ K is a typical ion temperature, $e$ is the Coulomb charge and $m_e$ the electron mass \citep[see Section 5.2.1 of][for details]{Laine_2012}. By estimating the ion resistance along the flux tube as $\mathcal{R}_{\rm i} \sim \frac{a_p}{\pi R_p^2\sigma_i}$, we find $\mathcal{R}_{\rm i} /\mathcal{R}_{\rm tot} \lesssim$10$^{-9}$ for all scenarios explored in this work.
Accounting for partial ionization increases $\mathcal{R}_i$ by a factor of $\big[ 1 + \frac{\sigma_{\rm en}(2k_B T_i)^2}{\chi_e e^4}\big]$, where $\chi_e$ is the ionization fraction and $\sigma_{\rm en}\sim$10$^{-16}$-10$^{-15}$ cm$^2$ the electron neutron collision cross section. Even for $\chi_e \sim 10^{-4}$, the flux tube resistance remains negligible ($\mathcal{R}_{\rm i} /\mathcal{R}_{\rm tot} \lesssim$10$^{-5}$).
} 
For cases where we retrieve $\mathcal{R}_{\rm tot} = \mathcal{R}_{\rm *}<\mathcal{R}_{\rm p}$, we set the total resistance to that of the planet instead for self-consistency (i.e. $\mathcal{R}_{\rm tot}  \rightarrow\mathcal{R}_{\rm p}$). 

With $\mathcal{R}_{\rm tot}$ determined, the migration rate of Equation (\ref{eq:migration_rate}) can be evaluated. For a scalable reference, when $\mathcal{R}_{\rm tot} = \mathcal{R}_{\rm *}$, we find
\begin{equation}
\begin{split}
  \dot{a}_p  \sim & - 9.25 \times 10^{-4}{\rm \ au/Gyr} \Big( \frac{B_*}{100 {\rm \ G}} \Big) \\ & \times \Big( \frac{M_*}{M_\odot} \Big)^{3.05} \Big( \frac{0.02 {\rm \ au}}{a_p} \Big)^{3} \Big( \frac{R_\oplus}{R_p} \Big)\sqrt{1 - \frac{R_*}{a_p}},
\end{split}
\end{equation}
for Earth-like bulk density ($M_p \propto R_p^3$), $R_* \propto M_*^{0.8}$ and our fiducial stellar wind parameters. The Joule heating rate of Equation (\ref{eq:Planetary_Joule_heating}) can also be evaluated with $\mathcal{R}_{\rm tot}$, and we describe in the following section how this power is non-uniformly distributed throughout the planetary interior.

\subsection{Interior modeling} \label{subsec:Interior_modeling}

We now develop a thermal evolution model to assess how a Joule heated planet is impacted over its magnetic interaction with the star.
We consider fiducial planets composed of a silicate mantle and a pure iron core, with a fixed core mass fraction $M_{\rm core}/M_p = 33\%$ comparable to that of Earth. Details regarding the equation of state (EOS) parameters of the mantle and core are discussed in Section \ref{subsec:EOS}.
The interior structure is simplified with a 1D model to allow evolution over Gyr timescales. A purely spherically symmetric model is not appropriate for tidally locked planets, with permanent dayside and nightside obeying different surface boundary conditions. We instead develop a grid-based model to solve the structure equations for each hemisphere:

\begin{equation}
    \label{eq:dr_dm}
    \frac{ \partial r}{\partial m} = \frac{1}{2\pi r^2\rho},
\end{equation}

\begin{equation}
    \label{eq:dP_dm}
    \frac{\partial P}{\partial m} = -\frac{Gm}{2\pi r^4},
\end{equation}

\begin{equation}
    \label{eq:dT_dm}
    \frac{\partial T}{\partial m} =  \nabla \frac{\partial P}{\partial m},
\end{equation}
for the internal planetary radius $r$, pressure $P$, and temperature $T$ as functions of the enclosed internal mass $m$ of half spherical hemispheric shells.
Here, $\rho$ is the mass density of the interior, $G$ is the gravitational constant, and $\nabla \equiv \frac{d \ln T}{d \ln P}$ is the dimensionless temperature gradient of the interior.

For a given planetary mass $M_p$, the initial profile is solved inward from surface boundary conditions $(r,P,T) = (R_p,P_{\rm s}, T_{\rm eq})$ to the planetary center $m \rightarrow 0 $, where $T_{\rm eq}$ is an equilibrium surface temperature and $P_s$ is the surface pressure, set to a value of $1 {\rm \ bar}$, the minimum value of the EOS grids discussed in Section \ref{subsec:EOS}.\footnote{The choice of $P_s$ has no significant impact on our results. We confirm a posteriori that increasing $P_s$ to $10 {\rm \ bar}$ causes variations of $<0.1\%$ within the pressure profiles.}  Equations (\ref{eq:dr_dm}-\ref{eq:dT_dm}) are solved separately for each side, iterating over different values of $R_p$ until convergence within 1\% at the planetary center (i.e. $r(m\rightarrow 0) \rightarrow 0$). For the dayside, an equilibrium temperature 
\begin{equation}
\begin{split}
    T_{\rm eq,day} & = \Big( \frac{1}{16 \pi} \frac{L_*}{\sigma_{\rm SB} a_p^2} \Big)^{1/4} \\
    & = 2790{\rm \ K} \Big(\frac{L_*}{L_\odot}\Big)^{1/4} \Big( \frac{0.01 {\rm \ au}}{a_p}\Big)^{1/2},
\end{split}
\end{equation}
follows from the assumption of radiative balance, where $\sigma_{\rm SB}$ is the Stefan-Boltzmann constant and $L_*$ is the stellar luminosity, obtained via a $L_* \propto M_*^4$ scaling.
In the absence of a gas envelope, planetary albedo is provided solely by the dayside surface magma oceans and remains low \citep[$\lesssim$8\% for molten basalt and enstatite, see Figure 9 of][]{Modirrousta-Galian_2021}, so we ignore its effect. 
Safeguarded from stellar irradiation, the nightside surface is free to shed its surface heat, and its surface cooling is instead balanced by Joule heating, maintaining a surface temperature $T_{\rm eq,night}$.\footnote{To avoid rapid ($\sim$0.5 yr) and oscillatory temperature changes (by less than $0.001\%$), we assign the equilibrium values $T_{\rm eq,day}$ and $T_{\rm eq,night}$ to the dayside and nightside surfaces, respectively. This choice does not alter the long term behavior and stabilizes numerical calculations.}

We begin from an adiabat, a reasonable choice for a young planet which has yet to thermally relax from formation. The corresponding cooling gradient is given by 
\begin{equation}
    \nabla_{\rm ad} \equiv \frac{\alpha P}{c_P \rho},
\end{equation}
where $\alpha$ is the thermal expansivity and $c_P$ is the specific isobaric heat capacity.  
The dayside temperature gradient is thus initialized to $\nabla = \nabla_{\rm ad}$ and that of the night-side to $\nabla = \lambda \nabla_{\rm ad}$, where $\lambda$ is a fitting parameter fitted to ensure thermal equilibrium at the planetary center (i.e. $T_{\rm day}(m \rightarrow0) = T_{\rm night}(m \rightarrow 0)$) within a $1\%$ precision. 

From this initial thermal profile, the temperature evolution follows from energy conservation,

\begin{equation}
    \label{eq:dT_dt}
    c_P \frac{\partial T}{\partial t} = \frac{\partial L_{\rm cool}}{\partial m} + \frac{\partial \mathcal{P}_{\rm p}}{\partial m},
\end{equation}
where the Joule heating $\mathcal{P}_{\rm p}$ contribution of Equation (\ref{eq:Planetary_Joule_heating}) is opposed by the interior cooling luminosity $L_{\rm cool}$. 
The localized radial Joule heating experienced by a hemispheric shell element as current flows from nightside to dayside can be expressed as
\begin{equation}
    \frac{\partial \mathcal{P}_{\rm p}}{\partial m} \sim \frac{\mathcal{P}_{\rm tot}}{\mathcal{R}_{\rm tot}}\frac{\partial \mathcal{R}_{\rm p}}{\partial m} \sim \frac{\mathcal{P}_{\rm tot}}{\mathcal{R}_{\rm tot}} \frac{1}{\pi R_p^2\sigma_p}\frac{1}{2\pi r^2 \rho},
\end{equation}
where the resistance contribution of a radial element $dr$ is
\begin{equation}
    d \mathcal{R}_{\rm p} \sim \frac{1}{\sigma_p} \frac{dr}{\pi R_p^2}.
\end{equation}
Here, $\sigma_p$ is the electrical conductivity of the interior, a pressure and temperature dependent property discussed in Section \ref{subsec:EOS}.
Note that geometric factors have been ignored when evaluating $d\mathcal{R}_{\rm p}$, effectively treating the planet as cylindrical but assuming hemispherical shells of radius $r$. 
We verify a posteriori that the skin depth $\delta \equiv \frac{c}{\sqrt{2\pi \sigma_p \Omega_p}}\gtrsim R_p$ throughout  of the nightside of all planets considered in Section \ref{sec:results} allows the external stellar field to penetrate the entire nightside mantle mass and enables Joule heating.

For sub-Alfvénic cases where the stellar envelope dominates the total resistance  $\mathcal{R}_{\rm tot}$ is given by Equations (\ref{eq:R_star}-\ref{eq:Alfven_conductance}), the heating term can be expressed in terms of the Alfvén Mach number of the orbit ${\rm M}_A \equiv v_K/v_A$ :

\begin{equation}
    \label{eq:dP_p_dm_definition}
    \frac{\partial \mathcal{P}_{\rm p}}{\partial m} \sim \frac{1}{\pi^4} \frac{ B^2(\vec{a}_p) c^2 }{\sigma_pr^2\rho} {\rm M}_A^2s^2.
\end{equation}
We further substitute the Alfvén velocity and background ion density to express this power in terms of input model parameters,
\begin{equation}
\label{eq:Ohmic_power_no_B}
    \frac{\partial \mathcal{P}_{\rm p}}{\partial m} \sim \frac{1}{\pi^4} \frac{\Omega_P^2 c^2 }{\sigma_p}  \frac{\dot{M}_w}{\rho v_w r^2}\Big( 1 - \frac{R_*}{a_p} \Big),
\end{equation}
or for typical values,
\begin{equation}
\begin{split}
    \frac{\partial \mathcal{P}_{\rm p}}{\partial m} \sim & \  1.6 \times 10^{-15} {\rm \ W/kg} \Big( \frac{R_\oplus}{r}\Big)^2 \Big( \frac{4 {\rm \ g/cm^{3}}}{\rho} \Big) \Big( \frac{1 {\rm \ S/m}}{\sigma_p}\Big) \\
    & \times \Big( \frac{1 {\rm \ day}}{P_p}\Big)^2 \Big( \frac{\dot{M}_w} {10^{-12} M_\odot {\rm yr^{-1}}}\Big) \Big( \frac{100 {\rm \ km\ s^{-1}}}{v_w} \Big)s^2. \
\end{split} 
\end{equation}
The resulting nightside surface equilibrium temperature is
\begin{equation}
    \label{eq:T_eq_n}
    T_{\rm eq,night} = \Big(\frac{\Delta m}{2 \pi R_p^2 \sigma_{\rm SB}} \frac{d \mathcal{P}_p}{dm} \Big|_{\rm m=M_p/2} \Big)^{1/4},
\end{equation}
or
\begin{equation}
    T_{\rm eq,night} \sim  450 {\rm \ K} \Big( \frac{\Delta m}{1\% M_p} \Big)^{1/4} \Big( \frac{R_\oplus}{R_p}\Big)^{1/2} \Big( \frac{\frac{\partial \mathcal{P}_{\rm p}}{\partial m}}{10^{-15} {\rm \ W/kg}}\Big)^{1/4}.
\end{equation}
Here, $\Delta m$ is the skin depth of the radiating outer surface, which is challenging to constrain. We fix $\Delta m = 1\% M_p$ in our simulations, but note that this choice has a minimal effect on  $T_{\rm eq,n}$. In practice, Equation (\ref{eq:T_eq_n}) must be solved for implicitly, as $\rho$ and $\sigma_p$ are temperature dependent.

To model the interior cooling $L_{\rm cool}$, we first include conduction through hemispheric half shells of radial width $\delta r$,
\begin{equation}
\label{eq:deltaL_cond}
    \delta L_{\rm cond} = -2 \pi r^2 k_{\rm cond} \frac{\partial T}{\partial r},
\end{equation}
where $k_{\rm cond}$ is the thermal conductivity.
We also account for convective cooling, which is expected for global magma oceans and liquid iron cores, but potentially also for solid layers which can undergo fluid‑like continuous deformation over geological timescales due to extreme temperatures and stresses. We assess whether the interior behaves in a turbulent, vigorously convecting regime by evaluating the Rayleigh number:
\begin{equation}
    \label{eq:Ra_def}
    {\rm Ra} \equiv \frac{\rho g \alpha l^3}{\eta\kappa}\Delta T_{\rm sup}.
\end{equation}
Here, $g \equiv \frac{2G m}{r^2}$ is the gravitational acceleration,\footnote{We verify a posteriori that variations in the $r(m)$ profiles of the two hemispheres are sufficiently negligible ($\lesssim$2$\%$) to allow the use of spherically symmetric gravitational acceleration and potential energy in Section \ref{sec:results}. However, this approximation may fail once substantial portions of the nightside mantle are fractured and potentially removed.} $l$ is the characteristic mixing length of a convecting element, $\eta$ is the dynamic viscosity, $\kappa \equiv \frac{k_{\rm cond}}{\rho c_P}$ is the thermal diffusivity and $\Delta T_{\rm sup}$ is the super-adiabatic temperature difference driving convection: 
\begin{equation}
    \label{eq:DT_cool}
    \Delta T_{\rm sup} = \int_{\rm layer} \Big[ \Big( \frac{\partial T}{\partial r} \Big)\Big|_{\rm ad} - \Big( \frac{\partial T}{\partial r} \Big)\Big] dr.
\end{equation}
We compute $\Delta T_{\rm sup}$ to assess whether buoyancy forces drive convection  over a given interior layer, defined as regions within either the silicate mantle or the iron core of a single phase (see Section \ref{subsec:EOS}).
The mixing length $l$ is a poorly known parameter, and we use a value of $l = 0.82 D$, where $D$ is the radial length of each single-phase layer, typical for global magma ocean models \citep[e.g.][]{Zhang_2022}.
Convective heat flow occurs if Ra is greater than the critical value of ${\rm Ra_c} \sim$1000-2000 required for the onset of convection \citep{Koschmieder_1993}.
In turbulent regimes, large-eddy simulations of Rayleigh–Bénard convection by \citet{Samuel_2022} relate Ra to the Nusselt number Nu, a dimensionless parameter representing the ratio of total to conductive heat transfer across a fluid boundary, with a best-fit power-law of ${\rm Nu = (0.074 \pm 0.009) Ra^{(0.317 \pm 0.007)}}$.
For turbulent layers, we employ this scaling to compute the convective flux
\begin{equation}
\label{eq:deltaL_conv}
    \delta L_{\rm conv} = \delta L_{\rm cond} {\rm Nu},
\end{equation}
from which we obtain the total cooling $\frac{\partial L_{\rm cool}}{\partial m} \approx \frac{\delta L_{\rm cool}}{\delta m}$ of each mass element $\delta m$ in our grid-based calculation. 

\subsection{Interior Equation of State}
\label{subsec:EOS}

To solve the interior model presented in Section \ref{subsec:Interior_modeling} for the silicate mantle and metallic core, we require several thermodynamic and transport properties of planetary interiors: volume mass density $\rho$, isobaric heat capacity $c_P$, thermal expansivity $\alpha$, dynamical viscosity $\eta$, thermal conductivity $k_{\rm cond}$ and importantly electrical conductivity $\sigma_p$. We adopt the PALEOS framework of \citet{Attia_2026}, a unified and phase-aware EOS model that self-consistently combines modern literature for both the mantle and the core. Enstatite (MgSiO$_3$), a predominant component of the Earth's mantle, is used as a proxy for the mantle in this model, and a pure iron core is assumed. We directly employ the PALEOS formalism, which provides $(P,T)$-dependent grids for $\rho$, $c_p$ and $\alpha$, and refer the interested reader to \citet{Attia_2026} for a complete description of the model.
For the remaining transport properties, we construct our own (P,T) grids following the same philosophy as PALEOS, combining modern experimental and theoretical constraints into a unified, phase-aware dataset. 

\begin{figure*}[t]
\subfigure[Electrical conductivity ($\sigma_p$)]{\includegraphics[width=5.94cm]{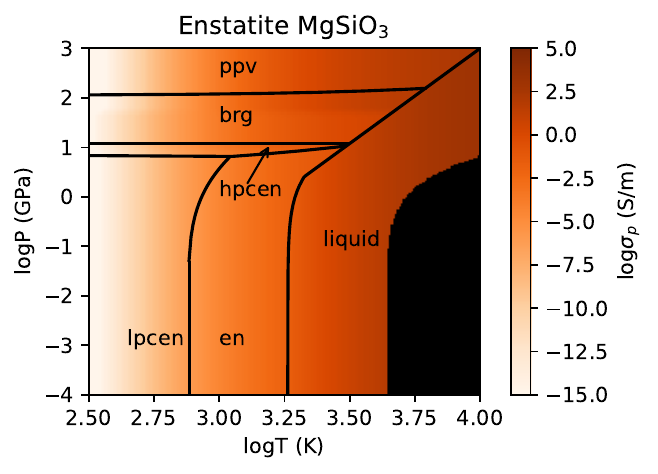}\label{subfig:mantle_sigma_p}}
\subfigure[Thermal conductivity ($k_{\rm cond}$)]{\includegraphics[width=5.94cm]{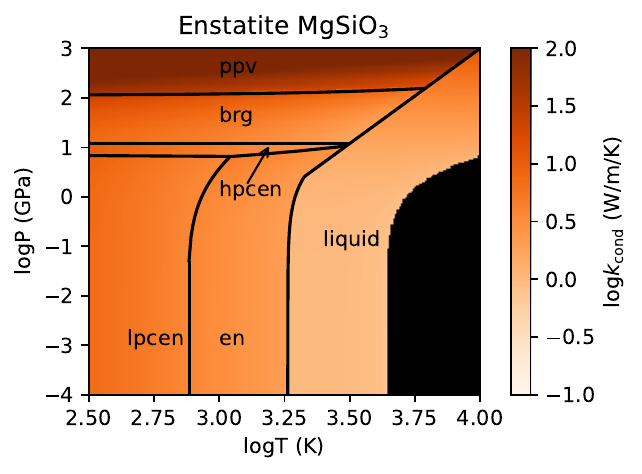}\label{subfig:mantle_k_cond}}
\subfigure[Viscosity ($\eta$)]{\includegraphics[width=5.742cm]{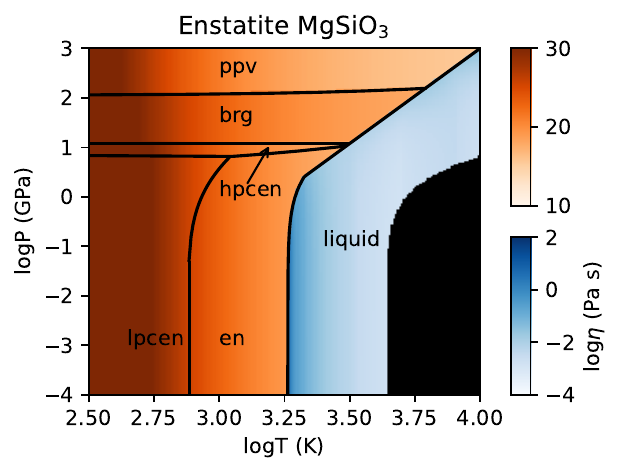} \label{subfig:mantle_eta_eff}}
\caption{Transport properties ($\sigma_p$, $k_{\rm cond}$, $\eta$) of enstatite (MgSiO$_3$) as a function of temperature $T$ and pressure $P$. Black curves indicate the boundaries between the 6 phases considered in the PALEOS model \citep{Attia_2026}: low-pressure clinoenstatite (lpcen), high-pressure clinoenstatite (hpcen), orthoenstatite (en), bridgmanite (brg), post-perovskite (ppv) and liquid. The black area denotes the vapor and supercritical regimes which are unresolved by the PALEOS framework and outside the parameter space explored in this work.}

\label{fig:mantle_heat_transport}
\end{figure*}

For the temperature and pressure expected in USP interiors, enstatite appears in several distinct phases.
Firstly, with sustained equilibrium temperatures above the PALEOS melting curve of 
\begin{equation}
    \label{eq:mantle_solidus}
    T_{\rm melt} = \begin{cases} 
  1831 {\rm \ K} \Big( 1 + \frac{P}{4.6 {\rm \ GPa}} \Big)^{0.33},&  P < 2.55 {\rm \ GPa}, \\ 
  6000 {\rm \ K} \Big( \frac{P}{140 {\rm \ GPa}} \Big)^{0.26} , & P \geq 2.55 {\rm \ GPa},
\end{cases}
\end{equation}
surface magma oceans are expected on the dayside. The otherwise solid enstatite either adopts its pyroxene structure at low pressures ($\lesssim$12 GPa), a series of parallel chains of silicate units, or its perovskite structure at high pressure ($\gtrsim$12 GPa), for which higher compression rearranges the lattice into a 3-D cubic-like structure. 
There are three distinct classes of MgSiO$_3$ pyroxene considered in PALEOS with phase relations constrained by \citet{Sokolova_2022}: the room pressure and temperature clinoenstatite (lpcen), the orthoenstatite configuration (en) stable at Earth's upper mantle temperatures and the resurgence of high-pressure clinoenstatite (hpcen), more stable than en under compression. 
The perovskite phase of MgSiO$_3$ is known as bridgmanite (brg) and, under extreme compression \citep[$P\gtrsim$120 GPa,][]{Ono_2005}, the 3-D brg structure is condensed into a 2-D sheet-like structure, referred to as the post-perovskite (ppv) phase. The MgSiO$_3$ phase diagram is displayed in Figure \ref{fig:mantle_heat_transport}.

For each enstatite phase, we  first combine the existing literature for thermal conductivity.
For lpcen and hpcen, we use the $k_{\rm cond}$ model of \citet{Maierova_2012}, built from experimental clinopyroxene data. For en, we instead use the $k_{\rm cond}$ best-fits of \citet{Guo_2024} for their iron-depleted orthoenstatite sample (see their Table 4). At higher pressures, \citet{Ohta_2012} measured $k_{\rm cond}$ for brg and ppv, and we adopt their best-fit scalings (see their Equation 4). The thermal conductivity of liquid MgSiO$_3$ is taken from the results of \citet{Deng_2021}, which are well represented by a best-fitting power-law (see their Equation 5). 

We then shift our attention to $\eta$, which governs convective cooling. For MgSiO$_3$ melt, we use the modified Vogel-Fulcher-Tammann (VFT) fits of \citet{Luo_2021} to their molecular dynamics simulations over mantle conditions of $2100 {\rm \  K}< T < 5000{\rm \ K} $ and $P<140 {\rm \ GPa}$ (see their Figure 1). For the temperature gap between the low-pressure solidus ($T\approx$1857 K) and the temperature regime explored by \citet{Luo_2021}, we perform our own VFT analytical fits to the data of \citet{Cochain_2017} (see their Figure 3 for MgSiO$_3$). For extreme compressions, we refer to the similar fits of the later work of \citet{Luo_2025}, which extend the viscosity calculations to $5000 {\rm \ K} < T < 14000 {\rm \ K} $ and $P< 1200 {\rm \ GPa}$ (see their Section 3.4). 

We also consider the effective viscosity $\eta_{\rm eff} \equiv \frac{\sigma_{\rm stress}}{3 \dot{\varepsilon}_{\rm disl}}$ of the solid phases, where $\dot{\varepsilon}_{\rm disl}$ is the strain rate and $\sigma_{\rm stress}$ the differential stress applied on the rock. The combined action of diffusion creep and dislocation creep continuously deforms the solid mantle, behaving like a convecting fluid over geological timescales. The low-pressure en phase is mechanically strong, with high effective viscosities of $\sim$$10^{20}$ ${\rm Pa \cdot s}$ reported by \citet{Bystricky_2024}, and we adopt their best-fit flow law with a typical creep rate of $\dot{\varepsilon} = 10^{-15} {\rm \ s^{-1}}$. In lack of similar flow laws for clinoenstatite, we extrapolate these orthoenstatite measurements to lpcen and hpcen as a proxy. Bridgmanite under pressures of $\sim$20-120 GPa is the mantle mineral with highest effective viscosities of $\sim$$10^{21}-10^{22}$ ${\rm Pa \cdot s}$ reported by \citet{Tsujino_2022}, from which we adopt the fit parameters for dislocation creep of their D111 experiment (see their Table S2). Lastly, the effective viscosity of ppv is poorly known, ranging from 5 orders of magnitude greater than that of brg to two orders of magnitude lesser according to \citet{Tackley_2013}, from which we adopt the lower-bound on $\eta_{\rm eff}$ in lack of better constraints.\footnote{The uncertainty in $\eta_{\rm eff}$ for the ppv phase does not impact the results presented in Section \ref{sec:results}, as the mantle of Earth-mass planets never reaches the pressures of $\gtrsim$120 GPa for ppv stability. However, the chosen lower bound on $\eta_{\rm eff}$ could favor convection if one were to either increase $M_p$ or decrease $M_{\rm core}/M_p$.}

For electrical conductivity, careful considerations are crucial as $\sigma_p$ can vary by orders of magnitude with $T$ and directly sets the local Joule heating rate $\frac{\partial \mathcal{P}_p}{\partial m}$. Electrical conductivity is well-parameterized with Arrhenius relations of form:
\begin{equation}
    \label{eq:sigma_arrhenius}
    \sigma_p = \sigma_0 \exp \Big( - \frac{H}{k_BT} \Big),
\end{equation}
where $\sigma_0$ is a constant offset, $H$ is the activation enthalpy and $k_B$ is the Boltzmann constant. For the low-pressure phases lpcen and en, we adopt the best-fit values of $\sigma_0 \approx$10$^{1.09}$ S/m and $H \approx$1.11 eV reported by \citet{Zhang_2012}, choosing their pure MgSiO$_3$ sample. For brg, the activation enthalpy increases under high compression, with \citet{Okuda_2024} reporting values up to $\approx$1.3 eV at $\sim$64 GPa. We adopt their best-fit values for brg and extrapolate the activation enthalpy of $1.3 {\rm \ eV}$ to the ppv phase in lack of better experimental constraints. For hpcen which lies in a pressure gap between the \citet{Zhang_2012} and \citet{Okuda_2024}, we impose a Hermite cubic to smoothen the transition between the two analytic relations. Lastly, \citet{Okuda_2024} also measured $\sigma_p$ for enstatite melt with higher activation enthalpy of $\approx$2.13 eV, which we adopt in our calculations. 

We also construct $\eta$ and $k_{\rm cond}$ grids for the iron core in order to resolve its thermal evolution. The electrical conductivity of iron is far greater ($\gtrsim$10$^6$ S/m) than that of silicates, making it crucial for planetary dynamo models \citep[e.g.][]{Dodds_2021}, but not for our considerations of the absorption of induced currents through the planet. We nonetheless build and use a $\sigma_p$ grid for the core for completeness. 

\begin{figure*}[t]
\subfigure[]{\includegraphics[width=5.94cm]{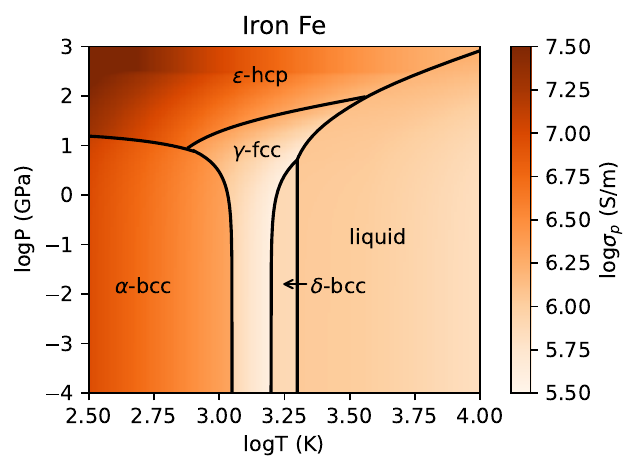}\label{subfig:core_sigma_p}}
\subfigure[]{\includegraphics[width=5.94cm]{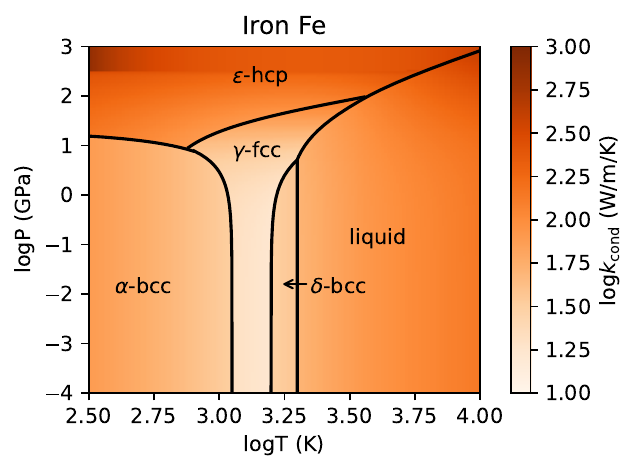}\label{subfig:core_k_cond}}
\subfigure[]{\includegraphics[width=5.742cm]{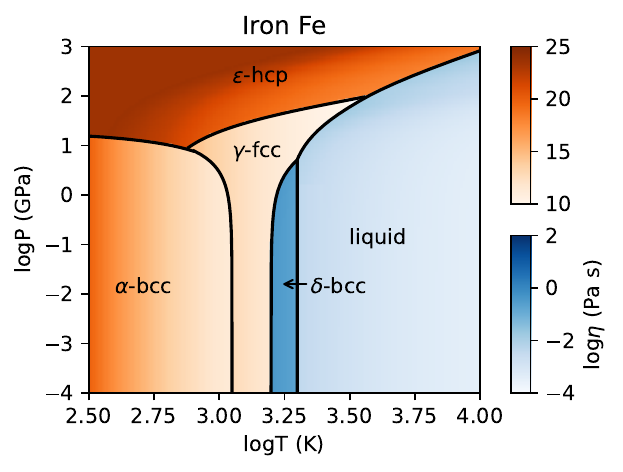} \label{subfig:core_eta_eff}}

\caption{Transport properties ($\sigma_p$, $k_{\rm cond}$, $\eta$) of iron (Fe) as a function of temperature $T$ and pressure $P$. Black curves indicate the phase boundaries between the 4 phases configurations considered in the PALEOS model \citep{Attia_2026}: body-centered cubic ($\alpha$-bbc and $\delta$-bbc), face-centered cubic ($\gamma$-fcc), hexagonal close-packed ($\varepsilon$-hcp) and liquid.}

\label{fig:core_heat_transport}
\end{figure*}

Solid iron adopts three configurations based on temperature and pressure: the ambient condition body-centered cubic phase ($\alpha$-bcc), the transitional face-centered cubic phase ($\gamma$-fcc) and the hexagonal close-packed phase ($\varepsilon$-hcp) found in the high pressure solid core of the Earth. Note that the body-centered cubic phase iron reappears near melting because its higher vibrational entropy lowers the Gibbs free energy at very high temperature, making the open bcc lattice thermodynamically favored again ($\delta$-bcc). The solid-solid phase transitions and triple points are constrained by \citet{Dorogokupets_2017}, while the iron melting curve of PALEOS is taken from \citet{Anzellini_2013}. The iron phase diagram is shown in Figure \ref{fig:core_heat_transport}.

For liquid iron, we use the self-consistent model of thermal and electrical conductivity  of \citet{Koker_2012} (see their Table 1), anchored to $P\lesssim$350 GPa and $T\lesssim$8000 K experimental data. As for viscosity, \citet{Assael_2006} combined $\rho \lesssim$7.1 g/cm$^3$, $T\lesssim$2500 K data and obtained a best-fit empirical law (their Equation 20). \citet{Kono_2015} later extended the ambient pressure measurements of \citet{Assael_2006} to $P \lesssim$6.5 GPa, and we use their Arrhenius fits (their Equation 6). For high compression ($\rho \gtrsim$10.7 g/cm$^3$), we refer to the recent dynamics simulations of \citet{Luo_2026} and their resulting viscosity map (their Equation 2). A Hermite cubic was used to smoothly cover the density gap between the results of \citet{Kono_2015} and \citet{Luo_2026}.

For $\alpha$-bcc, we adopt the calculations of \citet{Sha_2011} for $\sigma_p$ and those of \citet{Nikolov_2022} (see their Figure 3b) for $k_{\rm cond}$. 
For $\gamma$-fcc, \citet{Kleinschmidt_2023} self-consistently report measurements of $\sigma_p$ and $k_{\rm cond}$ and we use their preferred parameterization (their Equation 6 and 7). \citet{Kleinschmidt_2023} also report $\sigma_p$ and $k_{\rm cond}$ for $\varepsilon$-hcp, fit for 8 g/cm$^3$$< \rho <$13.5 g/cm$^3$, which we adopt over the corresponding pressures P$<$300 GPa. A higher-pressure extension to the electrical conductivity of the $\varepsilon$-hcp phase is obtained from the work of \citet{Pozzo_2016}.
In lack of similar extension for $k_{\rm cond}$, we assume high-pressure ($P>$300 GPa) $\varepsilon$-hcp iron obeys the Wiedemann-Franz law with theoretical Lorenz number $L_0 = 2.44 \times 10^{-8}$ W$\cdot$Ohm/K$^2$, giving $k_{\rm cond} = L \sigma_pT$. Similarly for the near-melting $\delta$-bcc, we use the results of \citet{Cezairliyan_1974} for $\sigma_p$ and obtain $k_{\rm cond}$ from the Wiedemann-Franz law.

Iron’s effective creep viscosity varies strongly across its bcc, fcc, and hcp phases. 
Values of $\sim$$10^{12}$-$10^{14}$ ${\rm \ Pa \cdot s}$ are measured by \citet{Jackson_2000} for the low $T$ $\alpha$-bcc and the $\gamma$-fcc phases, and we adopt their optimal fit parameters. The near-melting bcc resurgence instead displays much lower viscosities ($10^{-1}-10^{2} {\rm \ Pa \cdot s}$), expected to only be $\approx$40$\times$ greater than liquid values \citep{Belonoshko_2019}, a ratio fixed in our computations for $\delta$-bcc. Stable under core pressures, $\varepsilon$-hcp is a much stronger phase, and we apply the model of \citet{Nishihara_2023} which yields $\eta_{\rm eff} \gtrsim$10$^{19}$ ${\rm Pa \cdot s}$.

We present the assembled grids for the transport properties of enstatite in Figure \ref{fig:mantle_heat_transport}, and those for iron in Figure \ref{fig:core_heat_transport}.

\section{Results} \label{sec:results}

\begin{figure*}[t]
\includegraphics[width=18cm]{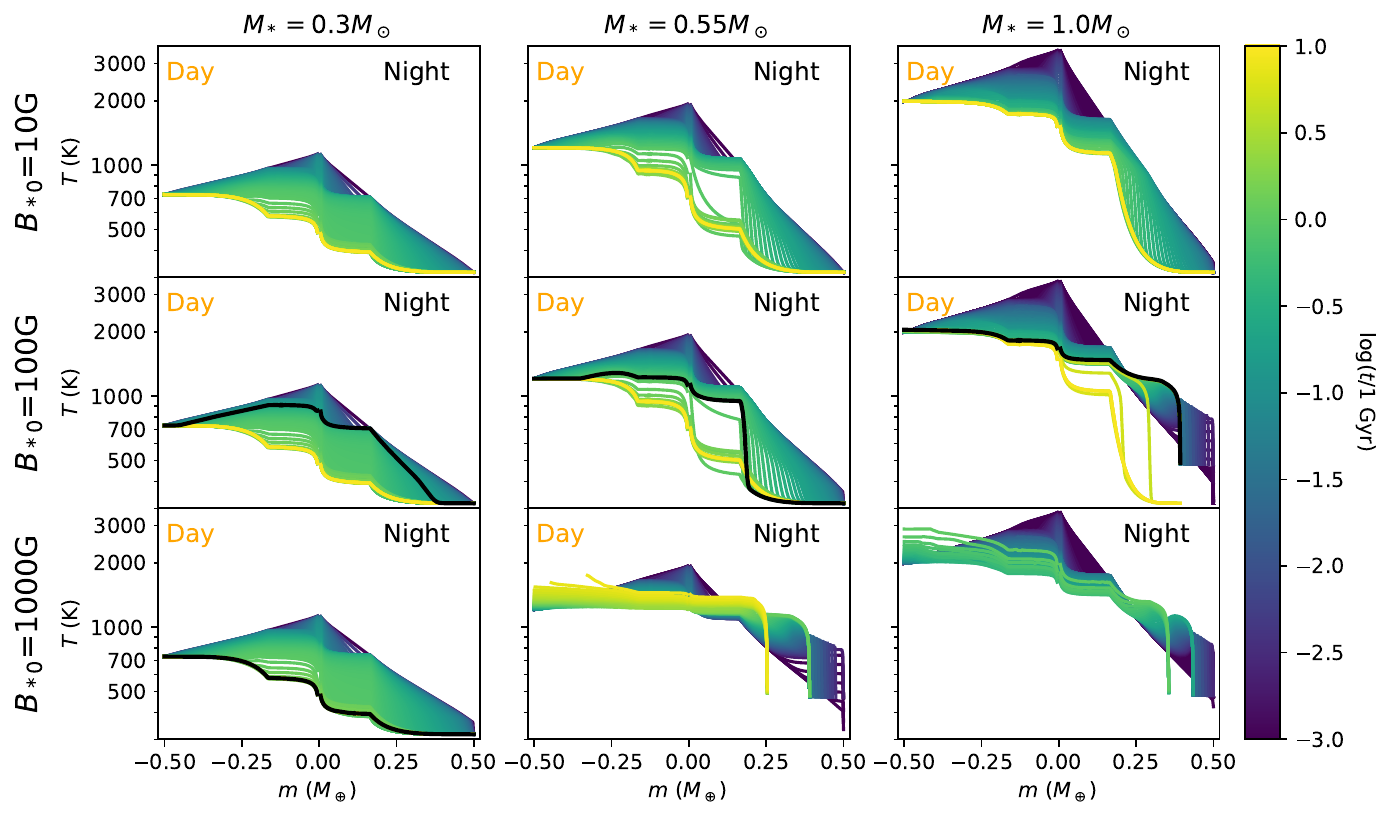}

\caption{Thermal evolution $T(m,t)$ of the interior of Earth-mass USPs with initial period of 1 day, as a function of time $t$ and cumulative mass  $m$ of hemispheric half shells. The left panels display models for a $0.3 M_\odot$ M dwarf host, the middle panels for a $0.55 M_\odot$ late-K host and the right panels for a solar-mass G host. Cases with initial stellar surface field intensities of $B_{\rm *0} =10{\rm \ G}$, $B_{\rm *0} =100{\rm \ G}$ and $B_{\rm *0}=1000{\rm \ G}$ are presented in the upper, middle and lower panels, respectively. For visualization, the dayside profile is presented with negative $m$ values and a color gradient is used to display different $t$ values, as indicated with a color bar. 
Black curves indicate transitions from sub-Alfvénic systems to super-Alfvénic (see Figure \ref{fig:period_evo}). Conditions for net heating are $B_{\rm *0}\gtrsim$100 G and $M_* \gtrsim$0.55$M_\odot$.
The outer surface is reestablished to deeper layers when we detect lithospheric failure (see text for details).
}
\label{fig:T_evo}
\end{figure*}

\begin{figure*}[t]
\includegraphics[width=18cm]{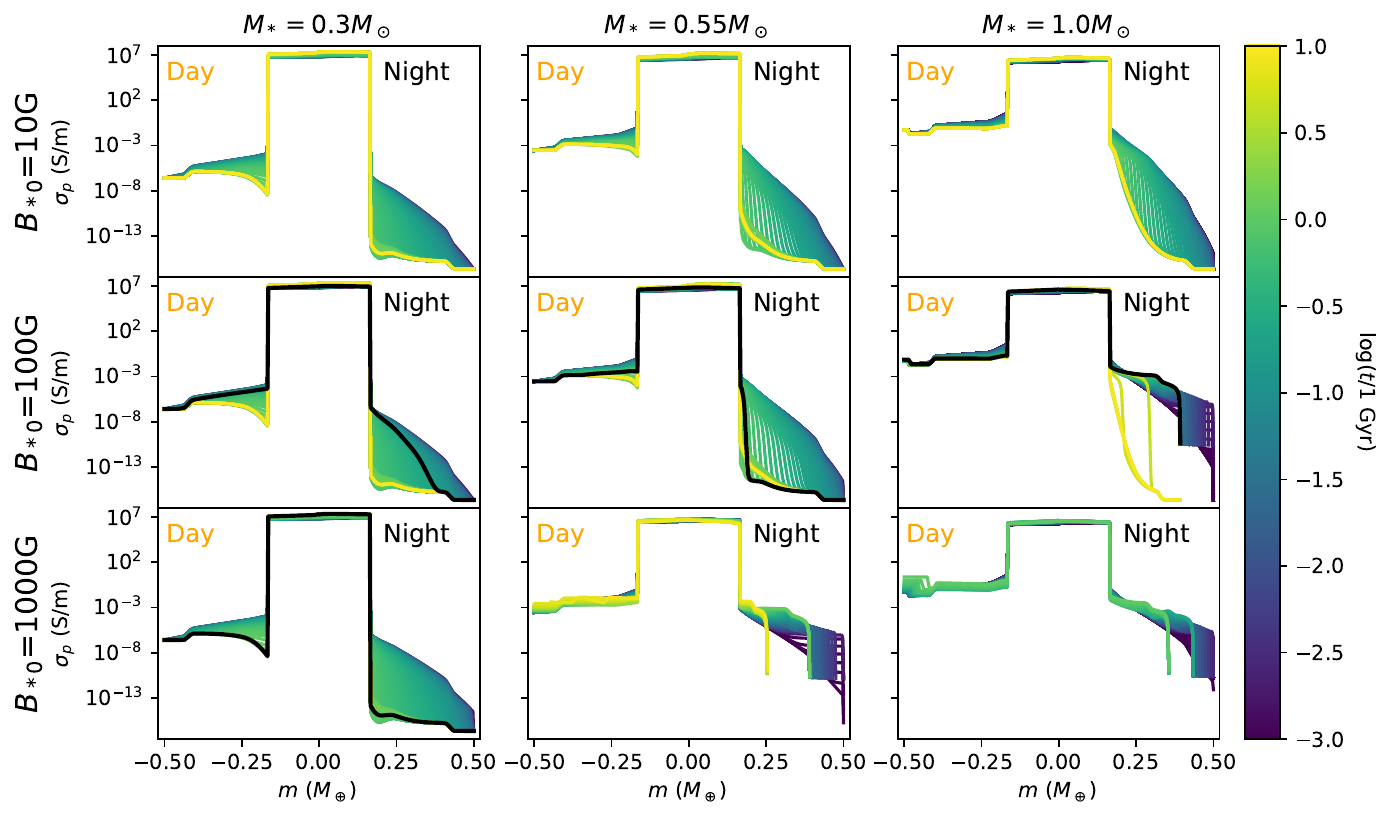}

\caption{Same as Figure \ref{fig:T_evo} for the evolution of the planetary electrical conductivity profiles $\sigma_p(m)$. 
}
\label{fig:sigma_p_evo}
\end{figure*}

\begin{figure}
    \centering
    \includegraphics[width=0.9\linewidth]{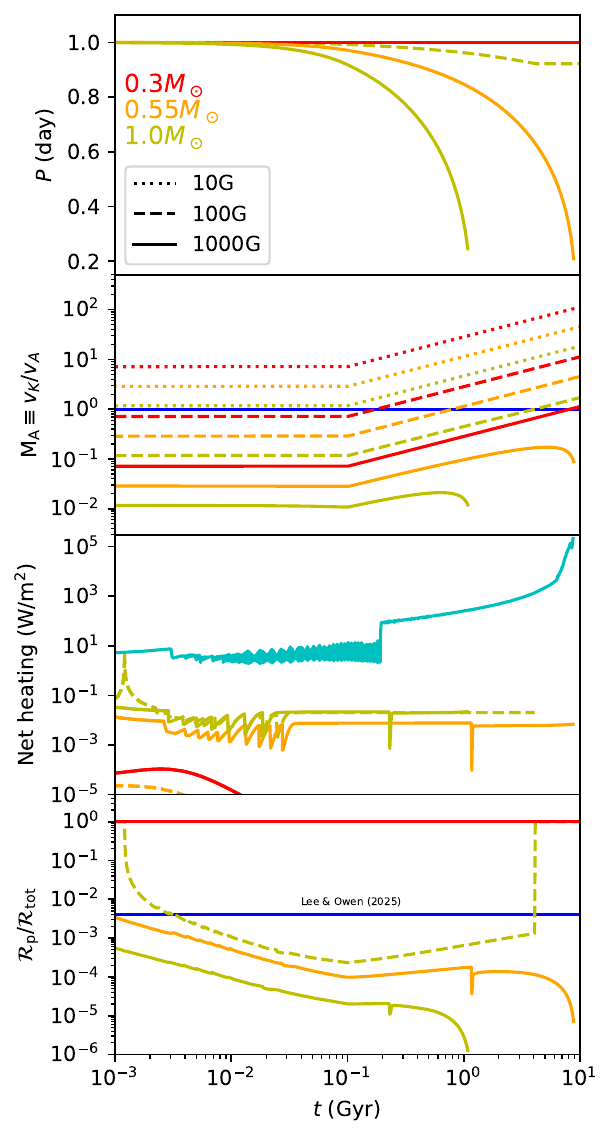}
    \caption{Orbital evolution of the planets of Figures \ref{fig:T_evo} and \ref{fig:sigma_p_evo}. Planets around $M_* = 0.3,0.55,1.0M_\odot$ hosts are displayed in red, orange and yellow respectively, while models with $B_{\rm *0}=10,100,1000 {\rm \ G}$ are represented by dotted, dashed and solid curves, respectively. Upper panel: decay of the orbital period $P$ due to magnetic drag. Note that models not shown in this panel overlap at $P= 1{\rm \ day}$, experiencing little to no magnetic drag. Upper-middle panel: Alfvén Mach number ${\rm M_A} \equiv v_K/v_A$ of the planets' orbit. A horizontal blue line indicates unity (${\rm M_A}=1$).
    Lower-middle panel: Net heating flux of the nightside surface for sub-Alfvénic systems. An additional cyan curve indicates heating of the dayside surface through magnetic drag.
    Discontinuities in the flux curves arise from the limited spatial resolution of the mass grids, as the surface is fractured (see text) and a new effective surface is defined at the next enclosed hemispheric shell with different $\sigma_p(r)$ and $T(r)$ values.
    Lower panel: Integrated planetary resistance relative to the total circuit resistance $\mathcal{R}_p/\mathcal{R}_{\rm tot}$ in sub-Alfvénic regimes. A horizontal blue line indicates the value of $4\times 10^{-3}$ used by \citet{Lee_2025}. For the $M_* = 0.55 M_\odot$ and $M_* =  M_\odot$ models with $B_{\rm *0} = 1000{\rm \ G}$, magnetic drag generates sudden drops in planetary resistance at 1.5 Gyr and 0.25 Gyr, respectively, corresponding to the fracture of $\approx$0.25$M_\oplus$ and  $\approx$0.15$M_\oplus$ of the nightside mantle. }
    \label{fig:period_evo}
\end{figure}

We use the model of Section \ref{sec:methods} to simulate the thermal and orbital evolution of Earth-mass planets with initial periods of $P = 1 {\rm \ day}$, embedded in the magnetic field of their hosts. We consider different types of main sequence hosts, ranging from a G star ($M_* = M_\odot$) to a late-K star ($M_* = 0.55 M_\odot$) and a late-M dwarf ($M_* = 0.3 M_\odot$). We further vary the initial stellar surface magnetic field strength from $B_{\rm *0} = 10 {\rm \ G}$ to $100 {\rm \ G}$ and $1000 {\rm \ G}$.
The systems are evolved either for $10 {\rm \ Gyr}$ to cover the typical ages of Kepler systems \citep{McDonald_2019}, or until magnetic drag delivers planets to their Roche limit,
\begin{equation}
    P_R = \sqrt{\frac{4\pi^2 (2.44)^3 R_p^3}{GM_p} } \sim 5.4 {\rm h},
\end{equation}
where they are tidally destroyed.
Figure \ref{fig:T_evo} presents the resulting thermal evolution profiles, Figure \ref{fig:sigma_p_evo} the evolution of the electrical conductivity profiles, while Figure \ref{fig:period_evo} displays the coupled orbital evolution. 
We first note that, for all models presented in this section, the iron core remains in the solid $\epsilon$-hcp or $\gamma$-fcc phases throughout the entire evolution. The nightside mantle is also fully solid (brg,  hpcen, lpcen or en) at all times, whereas thin surface magma oceans develop on the dayside of planets orbiting solar-mass host with $T_{\rm eq,day}$$\gtrsim$2000 K, extending to pressures of $\sim$2-10 GPa. 

We find that the orbit of an Earth-mass planet at $P = 1 {\rm \ day}$ around $B_{\rm *0} \lesssim$10 G hosts is super-Alfvénic for all three stellar types considered.
The weak field lines are broken by the relatively strong planetary perturbation, no closed circuit configuration is achieved, and the planetary interior is spared from Joule heating. Free to cool, the planet achieves high resistances ($ \mathcal{R}_p \gtrsim$10$^5$ Ohm) with electrical conductivity values of $\sigma_p \lesssim$10$^{-13}$ S/m.\footnote{These values are much lower than enstatite's electrical conductivity in the Earth’s mantle, mainly because radiogenic heating has been ignored in this section so the interior is comparatively cool (see Section \ref{subsec:radiogenic_heating}). } The planet experiences no significant magnetic drag with $\mid \dot{a}_p \mid \lesssim$10$^{-8}$ au/Gyr in Equation (\ref{eq:migration_rate}). The $B_{\rm *0}$ therefore needs to be greater than 10G to effect magnetically-driven orbital and thermal evolution of USPs.
Otherwise for $B_{\rm *0} \gtrsim$100 G, all systems are initially sub-Alfvénic and sustain the closed circuit of Figure \ref{subfig:circuit_diagram}.\footnote{ Periodic variations in the $B_*$ could temporarily drive USPs out of the sub-Alfvénic regime, interrupting Joule heating. This scenario would require the average field strength $\langle B_* \rangle \gtrsim$100 G to periodically decrease to $\lesssim \frac{P_p}{2\pi} \frac{GM_*}{R_*^3} \sqrt{\frac{\dot{M}_w}{v_w}} \sim$12 G $\Big(\frac{P_p}{\rm 1 day} \Big)\Big(\frac{M_*}{\rm M_\odot} \Big)^{-3/4}$ and therefore variations of $\Delta B_* \gtrsim 88\% \langle B_* \rangle$ with the required degree of variation becoming larger as the planet undergoes orbital decay. Most stars with $\Delta B_*$ measurements do not show such variations \citep[see Figure 3 of][]{Yamashita_2025}. Moreover, brief interruptions in Joule heating would average out over the much longer mantle cooling timescales ($\gtrsim$1 Myr), negligibly affecting the long-term heating rate.}

Stellar mass plays a separate role primarily through the deposition of irradiation heat which propagates into the nightside.
For example, around 0.3$M_\odot$ stars, $T_{\rm eq,day}$ is only $\sim$700 K, and 
the Joule heating delivered  ($\frac{\partial \mathcal{P}_{\rm p}}{\partial m}\lesssim$10$^{-15}$-10$^{-14}$ W/kg) is suppressed by the cooling of the interior ($ \mid\frac{\partial L_{\rm cool}}{\partial m} \mid \sim$10$^{-13}$-$10^{-11}$ W/kg), with little to no net heating to be reported in Figure \ref{fig:period_evo}. The colder temperature suppresses the conductivity (see Figure \ref{fig:sigma_p_evo}), raising the resistances to $\mathcal{R}_p =\mathcal{R}_{\rm tot} \gtrsim$10$^5$-10$^7$ Ohm. In other words, although we expect higher planet resistance to give rise to a higher rate of Joule heating, such a statement is only true when $\mathcal{R}_p \ll \mathcal{R}_{\rm tot}$. At these temperatures, $\mathcal{R}_p$ is so large that it overcomes $\mathcal{R}_\star$ and the planet behaves as an insulator, limiting the current flowing through the sustained circuit (Equation \ref{eq:P_tot_formula}).
Magnetic star–planet interactions are thus negligible for the thermal and orbital evolution of 1 day USPs around late-M dwarfs, given our model setup.

By comparison, around 1$M_\odot$ hosts, stronger irradiation sustains $T_{\rm eq,day} \gtrsim$2000 K and propagates to the nightside producing a warmer, and more conductive interior with $\mathcal{R}_p \sim$0.001-0.1 Ohm.
Consequently, stronger Joule heating ($\frac{\partial \mathcal{P}_{\rm p}}{\partial m}\sim$10$^{-11}$-10$^{-10}$ W/kg) overcomes interior cooling and sustains up to $T$$\sim$1200 K throughout the entire nightside mantle. Importantly, we note that Joule heating is not strong enough to melt the mantle, with a fully solid nightside structure preserved over the entire evolution.
The enstatite with initial conductivity  $\sigma_p\lesssim$10$^{-8}$-10$^{-4}$ S/m is heated over $t\lesssim$100 Myr to values of $\sigma_p \sim$10$^{-3}$-10$^{-2}$ S/m, comparable to that found in the Earth's upper mantle \citep[e.g. see Figure 4 of][]{Verhoeven_2021}. 

Focusing on 1$M_\odot$ host case but now examining the effect of different $B_{\star 0}$, the $1000 {\rm \ G}$ case undergoes tidal disruption at the Roche limit after 1.08 Gyr of evolution. The planet in the $B_{\rm *0}=100{\rm \ G}$ model also experiences magnetic drag. However, after $\approx$4 Gyr of evolution, the stellar surface field intensity decays to $\approx$10 G, at which point the planetary orbit becomes super‑Alfvénic (${\rm M}_A>1$), Joule heating is brought to an end, and interior cooling lowers the planetary conductivity profile. Orbital migration is then halted at $\approx$0.92 day as the sharp rise in $\mathcal{R}_p \rightarrow \mathcal{R}_{\rm tot}$ suppresses the dissipation of the planet's orbital energy $\mathcal{P}_{\rm tot}$.

The $M_*=0.55 M_\odot$ models behave as an intermediate case. For $B_{\rm *0} = 100 {\rm \ G}$, the interior cools similarly to the sub‑Alfvénic $M_* = 0.3M_\odot$ models, whereas the $B_{\rm *0} = 1000 {\rm \ G}$ case undergoes strong Joule heating comparable to the solar‑mass simulations and is tidally disrupted at the Roche limit after 8.81 Gyr. USPs orbiting late-K dwarfs therefore occupy a transitional regime between strong and weak magnetic star–planet coupling.

\begin{figure*}
    \centering
    \includegraphics[width=\linewidth]{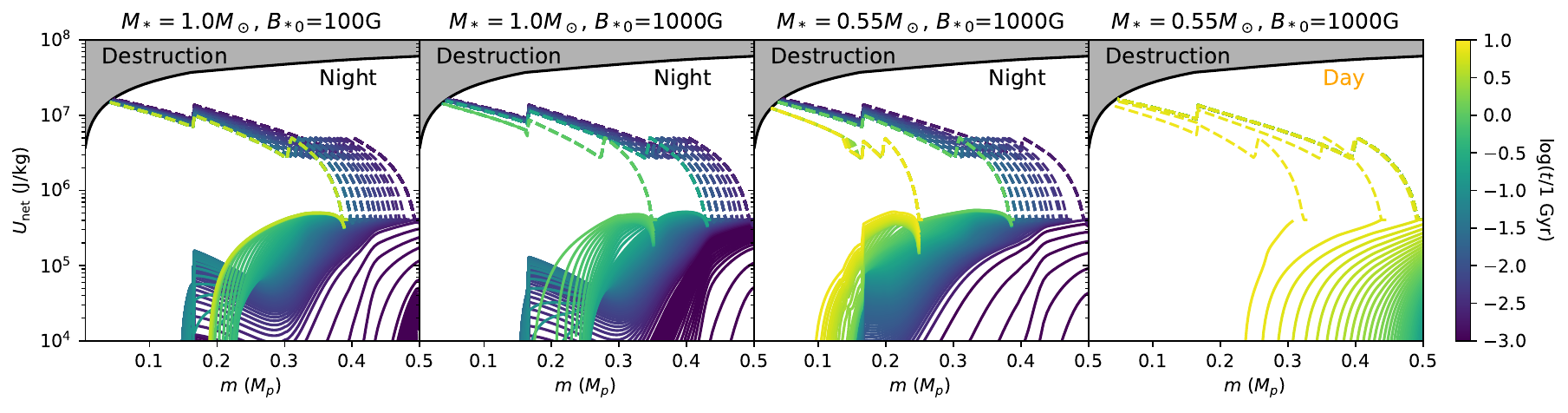}
    \caption{Specific energy locally delivered within the nightside interior of Joule heated USPs as a function of interior cumulative mass $m$ of hemispheric shells over the entire thermal evolution. The thermal energy $U_{\rm net}$ delivered (solid) is compared to the maximal lithosphere stress (dashed) $U_{\rm lit}$ that can be applied on the crust. The black curve indicate the planet's self-binding energy $U_g$, which bounds the energy required to destroy the planet (gray shaded area). 
    We only present the three cases for which a fraction of the mantle is broken ($U_{\rm net}>U_{\rm lit}$), with the solid surface of the planet around a $M_*=0.55 M_\odot$ host with $B_{\rm *0} = 1000 {\rm \ G}$ being fractured on both hemispheres.
    }
    \label{fig:Power_absorbed}
\end{figure*}

In case of strong Joule heating, is the dissipated heat enough to cause structural damage to the USPs?

If the net specific energy 
\begin{equation}
    \label{eq:U_net}
    U_{\rm net} \equiv \int \Big[ \frac{\partial L_{\rm cool}}{\partial m} + \frac{\partial \mathcal{P}_p}{\partial m}] dt  = \int c_P dT
\end{equation}
delivered to a hemispheric shell of mass $dm$ exceeds its gravitational binding energy $U_{g} \equiv 2Gm/r$, we expect the shell to be ejected from the planet. This outcome was predicted by \citet{Lee_2025} for the bulk mantle, and we revisit their result in Figure \ref{fig:Power_absorbed} with our more precise treatment of the conductivity profile and cooling of the planetary interior.

Our results do not support the outright destruction of the planet via Joule heating overcoming gravitational binding energy. This conclusion differs from the prediction of \citet{Lee_2025} primarily because interior cooling suppresses the nightside Joule heating surface flux by factors  $\gtrsim$25$\times$ from the values of 0.5-1.0 W/m$^2$ expected by \citet{Lee_2025} (see the middle lower panel of Figure \ref{fig:period_evo}). We also retrieve resistance ratios $\mathcal{R}_p/\mathcal{R}_{\rm tot} \sim$10$^{-5}$-10$^{-3}$ for the majority of the thermal evolution of Joule heated planets, which differ from the fixed value of $\approx$$4$$\times$10$^{-3}$ adopted by \citet{Lee_2025} and further explain why less Joule heating is absorbed in the planetary interior. 

Even if the planet is not completely destroyed at one go, intense Joule heating could still fracture its solid surface once the applied shear from deposited thermal energy surpasses the lithosphere’s maximum stress capacity. This process is referred to as Coulomb failure \citep[see][for a review on the rheology of the Earth's lithosphere]{Burov_2011}, governed by the Byerlee's Law,

\begin{equation}
    \label{eq:byerlee}
    \tau_{\rm crit} \equiv
    \mu_{\rm fric} \sigma_n + C,
\end{equation}
which constrains the maximal shear $\tau_{\rm crit}$ that can be applied on a lithosphere before failure, given the normal stress $\sigma_n$ applied \citep{Byerlee_1978}. Here, $\mu_{\rm fric}$ is a friction coefficient and $C$ a constant offset, which take values of 0.85 and $0{\rm \ GPa}$ for $P<0.2 {\rm \ GPa}$, respectively, and 0.6 and $0.05{\rm \ GPa}$ for $P\geq0.2 {\rm \ GPa}$. 

When rocks are heated, a thermal shear of $\tau_{\rm th} \sim \frac{\alpha K_T \Delta T}{2} \sim \frac{\alpha K_T U_{\rm net}}{2c_p}$ is applied \citep{Wong_2025}, where $\Delta T$ is the increase in temperature over time and $K_T$ the bulk modulus, which we read from PALEOS \citep{Attia_2026}. 
By nature of our hemispherically symmetric approach, $\tau_{\rm th}$ is global and applied uniformly throughout half-shells of mass $dm$. In other words, Joule heating is a global effect, rather than a localized stress.
Since the planet's surface acts as a plane of zero shear stress, the lithostatic pressure $P$ closely matches $\sigma_n$ and an estimate threshold for lithosphere failure can be obtained:
\begin{equation}
    \label{eq:Lithosphere_limit}
    U_{\rm net} \gtrsim U_{\rm lit} \equiv \frac{2c_p (\mu P +C)}{\alpha K_T}.
\end{equation}
We compare $U_{\rm net}$ and $U_{\rm lit}$ and conclude that lithosphere failure would occur at the surface of the $(M_*, B_{\rm *0})=(0.55M_\odot, 1000{\rm \ G}),(M_\odot, 100{\rm \ G}),(M_\odot, 1000{\rm \ G})$ models, which are highlighted in 
Figure \ref{fig:Power_absorbed}.

Fracturing the lithosphere negates its ability to maintain a coherent, pressurized, load‑bearing structure, effectively exposing the deeper layers to the outer vacuum/boundary conditions, causing depressurization and enhanced heat loss. 
Resolving the precise consequences of this scenario lies beyond the capabilities of our one‑dimensional interior structure model. We instead adopt the extreme limiting case, in which the fractured lithosphere is effectively removed from the calculation, 
establishing the underlying interior as the new surface.
We therefore couple lithospheric failure to the thermal evolution scheme by re-evaluating the condition $U_{\rm \ net} > U_{\rm lit}$ at the updated ``surface" of the fractured hemisphere. As the planets evolve, progressively larger portions of the nightside mantle satisfy this criterion and are fractured, as shown in Figures \ref{fig:T_evo} and \ref{fig:sigma_p_evo}. 

For the $(M_\odot,100{\rm \ G})$ case, we find that a total mass of $\approx$0.1$M_\oplus$, or $\approx$$30\%$ of the total nightside mantle mass, is fractured before the system transitions to the super-Alfvénic regime. In the $B_{\rm *0}=1000{\rm \ G}$ models, the fracturing process is further amplified as Joule heating strengthens with orbital decay ($\frac{\partial \mathcal{P}_{\rm p}}{\partial m} \propto  P_p^{-2}$). For the $(M_\odot,1000{\rm \ G})$ case, $\approx$45$\%$ of the nightside mantle mass ($\approx$0.15$M_\oplus$)is fractured before the planet is tidally destroyed after 1.4 Gyr. Lastly, the $(0.55M_\odot,1000{\rm \ G})$ system, which survives 8.81 Gyr of evolution, shows fractures affecting $\approx$75$\%$ of its nightside mantle mass by the time it reaches the Roche limit, that is $\approx$0.25$M_\oplus$ fractured. The greater extent of nightside fractures for the $(0.55M_\odot,1000{\rm \ G})$ system compared to the $(M_\odot,1000{\rm \ G})$ system is because the nightside mantle of the $0.55M_\odot$ cases begin $\sim$10-20\% colder than for a solar-mass host. A cooler initial state allows larger thermal stresses to accumulate prior to reaching the thermal equilibrium between Joule heating and internal cooling.

Interestingly, we find that $\approx$51$\%$ of the solid dayside mantle mass ($\approx$0.17$M_\oplus$) in the ($M_*=0.55M_\odot,B_{\rm *0} = 1000{\rm \ G}$) scenario is also fractured over time. The fracturing is driven, not by Joule heating over $t\lesssim$100 Myr as for reported nightside fractures, but by enhanced stellar irradiation as the planet undergoes magnetic drag over its long-term evolution (5.5 Gyr $\lesssim t \lesssim$ 8.81 Gyr), raising $T_{\rm eq,day}$ from $\approx$1200 K at $P_p$=1 day to $\approx$1600 K at $P_p=P_R \approx$0.21 day. None of the other planets displayed in Figure \ref{fig:T_evo} experience dayside fracturing, because they either host surface magma oceans (for $M_*=M_\odot$) or do not undergo significant orbital decay.

Fracture propagation is expected to remain confined to the outer mantle.
For nightside fractures, the initial interior temperature profile follows an adiabat while Joule heating maintains a near-isothermal $\sim$1200 K interior, and the net temperature increase from the fracture-driven resurfacing therefore decreases with depth, reducing the associated thermal strain. Consequently, $U_{\rm net}$ approaches zero in the deeper interiors on the nightside, ceasing the fracture propagation. Dayside fractures instead proceed until the tidal destruction of the planet at the Roche limit.

\section{Discussion} \label{sec:Discussion}

The thermal evolution calculations presented so far have focused exclusively on the impact of star-planet magnetic interactions. This choice has allowed us to directly quantify the impact of Joule heating on low-mass USPs, independently of other known heating mechanisms.
Here, we first discuss the impact of horizontal heat redistribution from the dayside to nightside hemispheres in Section \ref{subsec:horizontal_heat_transport} followed by considerations of radiogenic heating sources in the interior in Section \ref{subsec:radiogenic_heating}. 
In Section \ref{subsec:demographics}, we discuss the predicted weak effect of star-planet magnetic interactions for low-mass stars in the context of USP occurrence rates.
We then explore the implications of the predicted fractures of the nightside mantle, which include mass-loss from the fractured layers in Section \ref{subsec:mass_loss} and alterations to the planet's orbital dynamics in Section \ref{subsec:induced_eccentricities}. 

\subsection{Horizontal heat transport}
\label{subsec:horizontal_heat_transport}

\begin{figure*}[t]
    \centering
    \includegraphics[width=\linewidth]{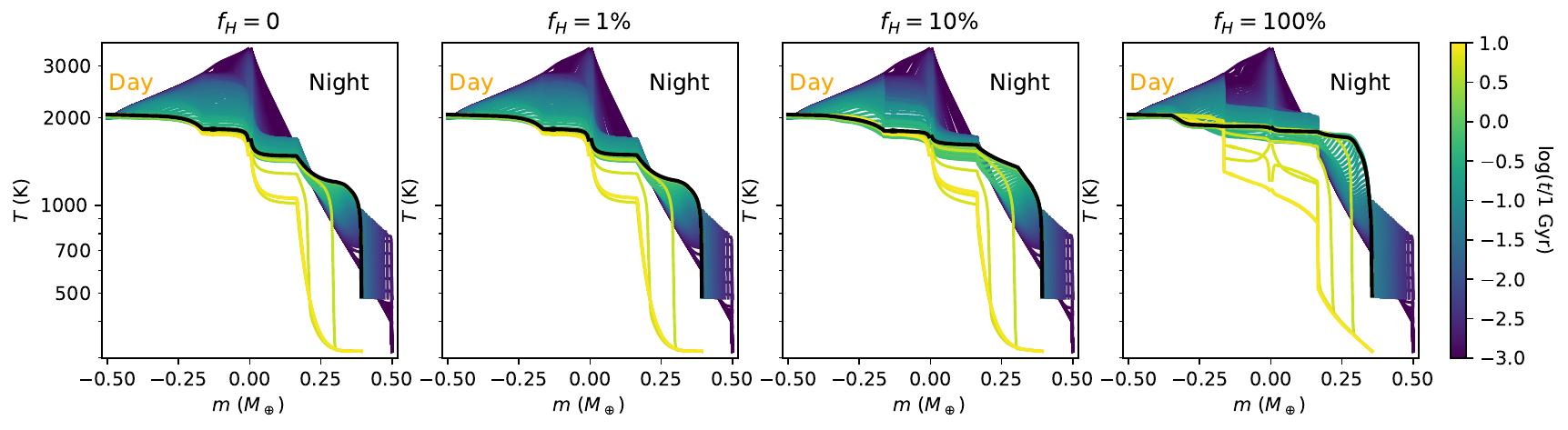}
    \caption{Thermal evolution of the interior of Earth-mass USPs with initial period of 1 day around solar-mass hosts with $B_{\rm *0} =100{\rm \ G}$. Each panel corresponds to a fixed value of the efficiency of heat transport $f_H$. Similarly to Figure \ref{fig:T_evo}, the dayside profiles are presented with negative $m$ values and a color gradient is used to display different $t$ values, as indicated with a color bar. 
    Black curves indicate transitions from sub-Alfvénic systems to super-Alfvénic (see Figure \ref{fig:period_evo}). An efficiency of $f_H \geq$10\% is required to see significant heating on the nightside.
    }
    \label{fig:f_H_transfer}
\end{figure*}

Accurately modeling dayside-to-nightside heat redistribution requires a departure from one-dimensional considerations, which lie beyond the scope of this work. 
Instead, we apply a simple estimate. We repeat the computations of Section \ref{sec:results} with an additional horizontal cooling term in Equation (\ref{eq:dT_dt}) $f_H\frac{\partial L_H}{\partial m}$, where $L_H$ is the horizontal cooling luminosity and $f_H$ a free horizontal cooling efficiency parameter. 
Similarly to the radial cooling model presented in Section \ref{subsec:Interior_modeling}, we first consider horizontal heat conduction through hemispherical shells of mass $\delta m$ with 

\begin{equation}
    \frac{\partial L_{\rm H}}{\partial m} \approx - \frac{2\pi r^2 \bar{k}_{\rm cond}}{\delta m} \frac{T_{\rm day} - T_{\rm night}}{\pi r}.
\end{equation}
For a given quantity $x$, note that the notations $x_{\rm day}$ and $x_{\rm night}$ are used to denote the dayside and nightside values, respectively, at enclosed mass $m$, while $\bar{x}$ is the mean of $x_{\rm day}$ and $x_{\rm night}$.
We again assess the stability of horizontal heat flow to convection with the horizontal Rayleigh number
\begin{equation}
    \label{eq:Ra_H}
    {\rm Ra_H} \equiv \frac{\bar{\rho} \bar{g} \bar{\alpha} l^3}{\bar{\eta} \bar{\kappa}}\mid T_{\rm day} - T_{\rm night}\mid, 
\end{equation}
and multiply $\frac{\partial L_{\rm H}}{\partial m}$ by the horizontal Nusselt number ${\rm Nu_H = (0.074 \pm 0.009) Ra_H^{(0.317 \pm 0.007)}}$ \citep{Samuel_2022} when ${\rm Ra_H > Ra_c} \sim$ 2000. We assume isotropic convective eddies, thus setting the horizontal mixing length $l$ to its value in the radial direction.  

In Figure \ref{fig:f_H_transfer}, we revisit the $M_* = M_\odot$, $B_{\rm *0} = 100{\rm \ G}$ case with efficiencies of $f_H = 1,10,100 \%$ and compare it with the $f_H=0$ calculation of Figure \ref{fig:T_evo}. 
The horizontal contribution $f_H \frac{\partial L_H}{\partial m}$ is simultaneously subtracted from Equation (\ref{eq:dT_dt}) for the dayside interior and added to the nightside.
Horizontal heat transfer drives a warmer final state on the nightside for models with efficiencies of $f_H \geq 10\%$, and a near-isothermal $\sim$2000 K interior for $f_H =100\%$.
Additionally, the horizontal heating of the nightside increases the total mass fractured from $\approx$0.1$M_\oplus$ to $\approx$0.155$M_\oplus$. Therefore, we conclude that any potential heat transport from one planetary hemisphere does not alter our findings and can even enhance lithospheric failure on the nightside.
In fact, we only see a $\approx$0.3\% increase in orbital distance from no heat redistribution ($f_H$=0) to maximal redistribution ($f_H$=100\%) due to larger fractures reducing $R_p$ by $\approx$6\% and $M_p$ by $\approx$15\%. 
As shown in Equation (\ref{eq:migration_rate}), $\dot{a}_p \propto R_p^2/M_p$ so the aforementioned variations largely cancel each other out.

\subsection{Radiogenic Heating}
\label{subsec:radiogenic_heating}

Long-lived radiogenic isotopes of K, Th, and U are known to regulate the present-day thermal evolution of the Earth's mantle \citep{KamLAND_2011}, while the short-lived isotopes  $^{60}$Fe and especially $^{26}$Al drove the early melting and differentiation of solar system bodies \citep{Hutcheon_1989}. Although the prevalence of radionuclides in the typical USP remains uncertain, many exoplanetary systems could have been enriched in $^{26}$Al to similar levels as those of the early Solar System \citep{Gounelle_2015}.

Here, we combine radiogenic heating with Joule heating to evaluate how the presence of radioactive nuclides modifies our results. An additional term $H_{\rm nucl}$ is included in Equation (\ref{eq:dT_dt}) to account for heat production rates of six geologically important nuclides: ${\rm ^NX}$ = [$^{26}$Al, $^{40}$K,$^{60}$Fe,$^{232}$Th, $^{235}$U, $^{238}$U]. We make use of the calculated heat production rate parameters of \citet[][their Table 2]{Ruedas_2017}, who write the specific power released per isotope as 
\begin{equation}
    \label{eq:H_nucl_isotope}
    H_{\rm nucl,^NX}(t) = H_{\rm 0,^NX} \exp\Big(-\ln(2) \frac{t}{t_{\rm 1/2,^NX}} \Big),
\end{equation}
where $H_{\rm 0,^NX}$ and $t_{\rm 1/2,^NX}$ are the specific heat production rate and half-life time of each species ${\rm ^NX}$. The total power released through the mantle is then
\begin{equation}
    \label{eq:H_nucl_mantle}
    H_{\rm nucl,mantle}(t) = \sum_{\rm ^NX} Z_{\rm X} \frac{\mu_{\rm ^NX}}{\mu_{\rm X}}{\rm \Big( \frac{^NX}{X}\Big)_0} H_{\rm nucl,^NX}(t),
\end{equation}
where $Z_{\rm X}$ is the initial mass fraction of each element ${\rm X}$ in the interior, $\frac{\mu_{\rm ^NX}}{\mu_{\rm X}}$ the mass ratio of $^{\rm N}$X and X, and ${\rm \Big( \frac{^NX}{X}\Big)_0}$ the isotopic abundances of the decaying species. 

So far, only a pure MgSiO$_3$ mantle has been considered. The uncertainty and variability in the expected composition of USP interiors make a precise assessment of the heat delivered by radioactive decay challenging, and instead we explore different compositional cases for the silicate mantle. 

We first consider a primitive Earth mantle (PEM), as defined and constrained from upper mantle rocks by \citet{Palme_2014} in their Table 4. This mantle composition corresponds to the silicate portion of Earth (mantle + crust) after core segregation but before chemical fractionation within the silicate Earth. The PEM dominated by MgO and SiO$_2$ contains a significant mass fraction of Al (2.38$\%$) and Fe (6.30$\%$), along with trace amounts of K (260 ppm), Th (0.0849 ppm) and U (0.00810 ppm). As for the initial abundances of the radiogenic isotopes, high-precision isotopic analyses constrain a value ${\rm \Big( \frac{^{26}Al}{Al}\Big)_0} = (5.27 \pm 0.17) \times 10^{-5}$ in the early solar nebula \citep{MacPherson_2010}. The modern value for the absolute abundance of $^{40}$K is  ${\rm \Big( \frac{^{40}K}{K}\Big)_0} = (1.1668 \pm 0.0008) \times 10^{-4}$ \citep{Naumenko_2013}, and that of the rare $^{60}$Fe isotope ${\rm \Big( \frac{^{60}Fe}{Fe}\Big)_0}=(1.06 \pm 0.24) \times   10^{-8}$ \citep{Tang_2012}. Lastly, $^{232}$Th is the main primordial thorium isotope and the isotopic abundances of $^{235}$U and $^{238}$U are 0.720\% and 99.274\%, respectively \citep{Laeter_2003}. 

\begin{figure}[t]
    \centering
    \includegraphics[width=\linewidth]{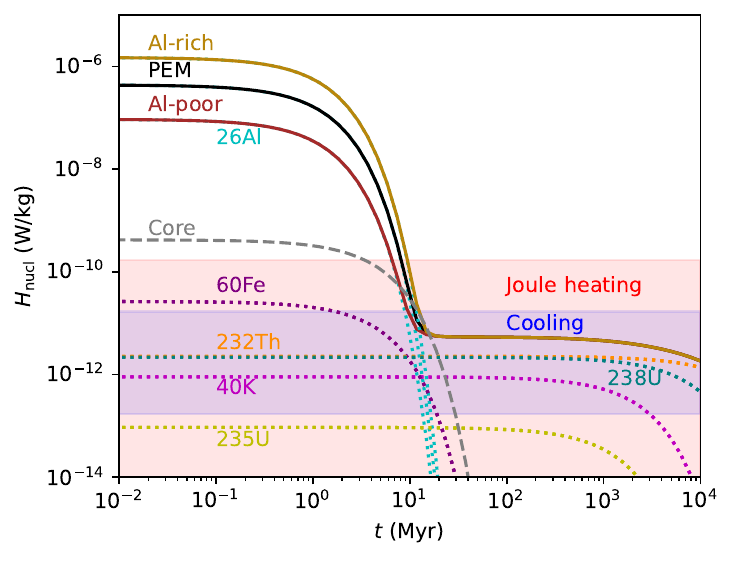}
    \caption{Radiogenic power delivered to the silicate mantle of USPs as a function of time. A black solid curve shows the cumulative mantle heating rate $H_{\rm nucl,mantle}$ for the  primitive Earth mantle composition (PEM) of \citet{Palme_2014}, which is compared to Al-rich (gold) and Al-poor (brown) compositional variations. Dotted curves represent the individual contributions of different radiogenic species, with $^{26}$Al being the dominant contribution for the first 10 Myr. A gray dashed curve displays radiogenic heating in the core $H_{\rm nucl,core}$ for which only the contribution of $^{60}$Fe is considered. For reference, the range of Joule heating and interior cooling rates retrieved in our calculations are represented by red and blue shaded areas, respectively. }
    \label{fig:Decay_power}
\end{figure}

We then explore alternative compositions based on inferred composition of exoplanetary mantles from polluted white dwarfs, thought to be one of the most powerful tool for measuring the bulk chemical composition of extrasolar planetary material.
Al/Si measurements span about an order of magnitude ($\approx$0.025-0.4) for polluted white dwarfs, the Sun and other solar systems bodies \citep{Zuckerman_2011,Rogers_2024}, and they are centered around the PEM value ($\approx$0.117). We therefore consider an Al-poor (Al/Si=0.025) and an Al-rich (Al/Si=0.4) variation of the PEM model. While these systems also vary in Fe/Si, the rarity of the radiogenic $^{60}$Fe isotope leads a power released $\gtrsim$1000$\times$ lesser than $^{26}$Al, with comparable half life-times. The mass fraction of Fe in the mantle is thus kept fixed to the PEM value for simplicity. However, the decay of $^{60}$Fe heats up the ${\rm Z_{\rm Fe}=1}$ metallic core, and we consequently include a core radiogenic heating contribution:
\begin{equation}
    \label{eq:H_nucl_core}
    H_{\rm nucl,core}(t) = \frac{\mu_{\rm ^{60}Fe}}{\mu_{\rm Fe}} \Big( \frac{ \rm ^{60} Fe}{\rm Fe} \Big)_0 H_{\rm nucl, ^{60}Fe}(t).
\end{equation}
The elements K, Th and U are too rare to be reliably detected in polluted white dwarfs. As such, we do not vary their mass fraction from PEM values, but do include them in the Al-poor and Al-rich calculations. The radiogenic decay parameters used are presented in Table \ref{tab:radiogenic_decay_parameter} and the resulting power delivered in Figure \ref{fig:Decay_power}, which demonstrates the complete dominance of radioactive heating by $^{26}$Al over other isotopes.

\begin{table*}
    \centering
    \begin{tabular}{c|cccccc}
        ${\rm ^NX}$ & ${\rm ^{26}Al}$ & ${\rm ^{40}K}$ & ${\rm ^{60}Fe}$ & ${\rm ^{232}Th}$ & ${\rm ^{235}U}$&${\rm ^{238}U}$ \\ \hline
        $t_{\rm 1/2, ^NX}$ (Myr) & 0.717 & 1248 & 2.62 & 14000 & 704 &  4468 \\ 
        $H_{\rm \rm 0,^NX}$ (W/kg) & 0.3583 & $2.8761 \times 10^{-5}$ & $3.6579 \times 10^{-2}$ & $2.6368\times 10^{-5}$ & $5.68402 \times 10^{-4}$ & $9.4946 \times 10^{-5}$ \\ 
        ${\rm \ ^NX/X}$ & $5.27 \times 10^{-5}$ & $1.1668 \times 10^{-4}$ & $1.06 \times 10^{-8}$ & 1 & $7.20\times 10^{-3}$ & 0.9927 \\ \hline
        ${\rm Z_{X,PEM}}$ & $2.38 \times 10^{-2}$ & $2.6 \times 10^{-4}$& $6.3 \times 10^{-2}$& $8.49 \times 10^{-8}$&$2.29 \times 10^{-8}$ & $2.29 \times 10^{-8}$\\ 
        ${\rm Z_{X,Al-Poor}}$& $5.10 \times 10^{-3} $ & $2.6 \times 10^{-4}$& $6.3 \times 10^{-2}$& $8.49 \times 10^{-8}$&$2.29 \times 10^{-8}$ & $2.29 \times 10^{-8}$ \\ 
        ${\rm Z_{X,Al-rich}}$ & $8.15 \times 10^{-2} $  & $2.6 \times 10^{-4}$& $6.3 \times 10^{-2}$& $8.49 \times 10^{-8}$&$2.29 \times 10^{-8}$ & $2.29 \times 10^{-8}$ \\ \hline
        ${\rm Z_{X,core}}$ & 0 & 0 & 1 & 0 & 0 & 0 \\
    \end{tabular}
    \caption{Radiogenic heating parameters for the six nuclides (${\rm ^NX = ^{26}Al, ^{40}K, ^{60}Fe, ^{232}Th, ^{235}U, ^{238}U}$) considered in the calculations of Section \ref{subsec:radiogenic_heating}. The half-life time $t_{\rm 1/2, ^NX}$ and specific heat production rate $H_{\rm \rm 0,^NX}$ are taken from \citet{Ruedas_2017}. For the primitive Earth mantle (PEM), the uniform mass fraction of each isotope in the mantle ${\rm Z_{X,PEM}}$ is taken from \citet{Palme_2014} and is varied to Al-poor (${\rm Z_{X,Al-Poor}}$) and (${\rm Z_{X,Al-rich}}$) mantle compositions. A pure iron core with ${\rm Z_{Fe,core}}=1$ is assumed.}
    \label{tab:radiogenic_decay_parameter}
\end{table*}

\begin{figure*}[t]
    \centering
    \includegraphics[width=\linewidth]{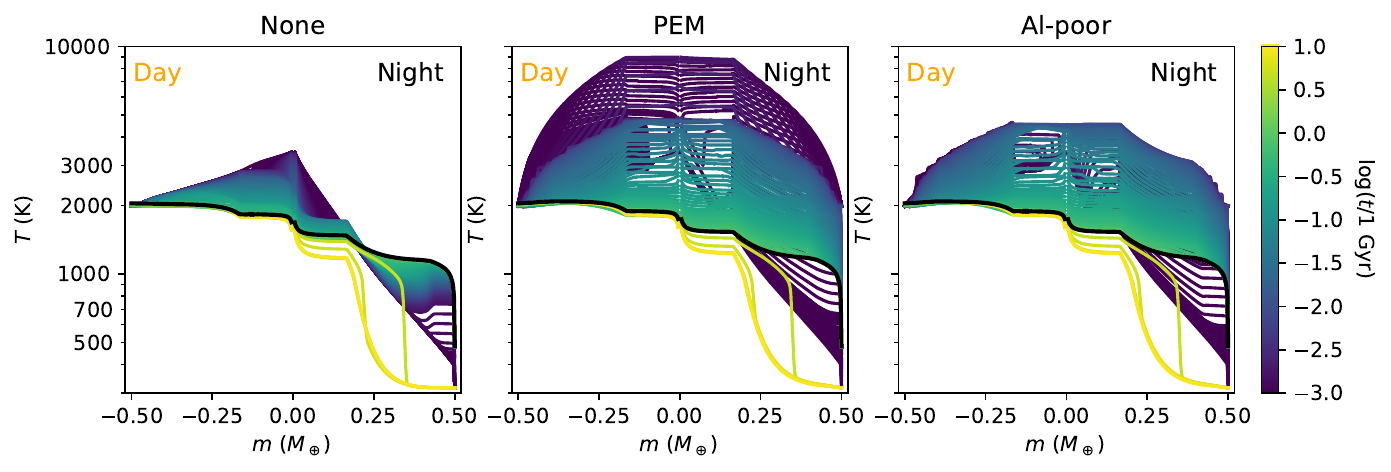}
    \caption{Thermal evolution of the interior of Earth-mass USPs with initial period of 1 day around solar-mass hosts with $B_{\rm *0} =100{\rm \ G}$, coupling Joule and radiogenic heating. The model of Section \ref{sec:results} without radiogenic heating (left panel) is juxtaposed with the addition of the radiogenic heating power $H_{\rm nucl}$, as given by Equations (\ref{eq:H_nucl_isotope}-\ref{eq:H_nucl_core}). We compare different abundances of radiogenic nuclides, starting with a primitive Earth mantle \citep[PEM,][]{Palme_2014} and then an Al-poor variations of the PEM composition (see Table \ref{tab:radiogenic_decay_parameter}). Similarly to Figure \ref{fig:T_evo}, the dayside profiles are presented with negative $m$ values and a color gradient is used to display different $t$ values, as indicated with a color bar. 
    Black curves indicate transitions from sub-Alfvénic systems to super-Alfvénic.) All models converge towards the same final state of thermal equilibrium.
    }
    \label{fig:radiogenic_heating}
\end{figure*}

In Figure \ref{fig:radiogenic_heating}, we show the resulting thermal evolution calculations with radiogenic heating for $(M_*, B_{\rm *0})=(M_\odot, 100{\rm \ G})$ and compare with the corresponding case presented in Section \ref{sec:results}. When incorporated into our calculations, a PEM abundance of $^{26}$Al melts the entire silicate interior and raises internal temperatures up to $\approx$9000 K at the core-mantle boundary within 1.5 Myr.\footnote{For the calculations presented in Figure \ref{fig:radiogenic_heating}, we allow the temperature of the initially solid nightside surface to exceed the lithospheric failure limit set by Equation (\ref{eq:Lithosphere_limit}), ignoring a potential fracture of the planetary surface to solely compare the power of radiogenic and Joule heating.} The early Earth itself never reached such high internal temperature, with constraints on the iron melting curve indicating that Earth’s interior temperatures never exceeded $\sim$6000–7000 K \citep{Alfe_2002}. Because the Earth accreted over several million years after CAI formation \citep{Yu_2011}, the vast majority of $^{26}$Al would have already decayed within earlier‑formed planetesimals. The PEM $^{26}$Al abundance therefore places an absolute, but not so meaningful upper bound on early radiogenic heating in the mantle of USPs. Increasing the initial abundance in the Al-rich scheme further drive peak temperatures above $10,000 {\rm K}$ within 0.3 Myr, beyond the enstatite vaporization curve of PALEOS and outside PALEOS's applicable parameter space. We consequently do not resolve the long-term evolution of this case, for which the planet would be vaporized. 

The depleted initial $^{26}$Al inventory in the Al-poor scheme provides a more realistic comparison for young USPs after the initial accretion process. For this case, radiogenic heating initially dominates Joule heating, sustains $T$$\sim$3000-4500 K in the interior and melts the nightside surface. Once $^{26}$Al is majorly depleted after 3 Myr, the interior is free of dominant radiogenic heating and cools until Joule heating and stellar irradiation respectively reestablish the nightside ($T$$\sim$1200 K) and dayside ($T\sim T_{\rm eq,d} \approx$2000 K) plateaus discussed in Section \ref{sec:results} for pure Joule heating models.

Including the decay of isotopes other than $^{26}$Al produces no measurable effect on our evolution calculations. We conclude that radiogenic heating has no long-term impact on thermal evolution calculations after $t\approx$100 Myr, and does not alter the final equilibrium state reached by Joule heating and interior cooling.

\subsection{Connection to USP Occurrence Rates} \label{subsec:demographics}

Under our fiducial model setup, 
Joule-heating driven orbital decay of sub-Earth USPs is relevant for $M_\star \gtrsim 0.55 M_\odot$. At face value, we may therefore expect lower occurrence rate of USPs around mid-late M dwarfs. Observations, however, report 
comparable rates between FGK and M stars \citep{Sanchis-Ojeda_2014,Dattilo_2023}, with new USP detections around late-M dwarfs continuing to expand the population \citep[e.g.,][]{Barkaoui_2024,Gillon_2024,Lee_2025b,Srivastava_2026}.
The lack of magnetic drag in our low stellar mass calculations therefore raises the question of how sub-Earth USPs around late-M dwarfs reached their present-day orbits.
We describe below potential pathways to reconcile our calculations with the observed population of USPs.

First, 
accounting for extra heating mechanisms (e.g., day-night heat redistribution discussed in Section \ref{subsec:horizontal_heat_transport}, radiogenic heating discussed in Section \ref{subsec:radiogenic_heating}) or starting with hotter initial state from the heat of formation (e.g., giant impact) will amplify the effect of Joule heating.
A hotter interior would possess a higher electrical conductivity, dropping the planet resistance so that $\mathcal{R}_p \ll \mathcal{R}_{\rm tot}$, rendering the planet a minor unit of resistance in the entire circuit, recovering $\partial \mathcal{P}_p/\partial m \propto \sigma_p^{-1}$.
There is no reason why the aforementioned extra heating mechanisms would operate exclusively around low mass M dwarfs. 
As we have seen in Sections \ref{subsec:horizontal_heat_transport} \& \ref{subsec:radiogenic_heating}, accounting for this extra heating for higher-mass hosts arrives at similar final states: horizontal heat redistribution accelerates the lithospheric fracture process causing an asymptote towards similar final $a_p$; radiogenic heating effects a short-term increase in interior temperatures which cool down to the same final state once the decaying isotopes are depleted.

Second, while we started our USPs at 1 day, the real initial starting period can already be shorter than 1 day. Magnetospheric truncation of protoplanetary disk expects the inner edge of the disk to be close to that of the rotation period of young stars \citep[e.g.,][]{Ghosh_1979,Koenigl_1991,Lee_2017,Batygin_2023}. Within a given young star cluster, low mass stars are observed to be systematically more rapid rotators \citep[e.g.,][]{Lee_2017,Popinchalk_2021} and a subset of disk-bearing stars is confirmed to have spin periods shorter than $\sim$1 day \citep[e.g.,][]{Rebull_2020}. A rocky USP may form at these extreme inner edges in situ, migrate in during gas disk phase (although placing small planets close to the inner edge depends sensitively on the accretion rate and instabilities within the disk itself; \citealt{Cevallos-Soto_2026}), or be shepherded in through dynamical interaction with neighboring planets \citep{Petrovich_2019,Pu_2019}. At closer-in separation with the host star, the higher irradiation on the dayside will propagate to the nightside, facilitating the Joule heating. 

We note that the two pathways described above are not mutually exclusive and will likely operate in tandem in nature.

\subsection{Joule-Driven Mass-loss} \label{subsec:mass_loss}

Here, we examine the ramifications of lithospheric failure and the fracturing
of the mantle due to either Joule heating on the nightside or increased stellar irradiation from magnetic drag on the dayside. If deeper layers were composed of global magma oceans or contained significant magma pockets, fractures would provide pathways for the melt to seep to the surface and drive active volcanism. \citet{Seligman_2024} analyzed a similar scenario of the melting of terrestrial planets by tidal heating, and concluded that the resulting volcanism could be detectable by the James Webb Space Telescope (JWST) for certain planets. However, the nightside mantle in the problem at hands is fully solid with $T \lesssim$1200 K (refer to Figure \ref{fig:mantle_heat_transport}), along with the fractured dayside of the $(M_*, B_{\rm *0})=(0.55M_\odot, 1000{\rm \ G})$ calculation, so we do not expect a similar buoyancy-driven melt transport.
Instead, the behavior of a solid mantle would critically depend on the intensity, depth and geometry of the lithospheric failure. 
As we mention in Section \ref{sec:results}, we expect a 3D large-scale fracture, but resolving the exact details of the morphology of the fracture and the byproduct debris is a subject of future work, likely requiring multidimensional geodynamical models similar to those that have been applied to super-Earth USPs such as LHS 3844b, GJ 486b and K2-141 b \citep{Meier_2021,Meier_2024, Meier_2026}.
Instead, we consider two limiting cases.

In the first, fractures depressurize the mantle while leaving most of the rock in place. In this conservative scenario, any volatiles trapped in the broken layers would be released, analogous to SO$_2$ ejections on Io sustaining its atmosphere \citep{Giles_2024}.\footnote{Although Io is on a sub-Alfvénic orbit inside the Jovian magnetic field, we emphasize that volcanism on Io is driven by tides, not Joule heating. There are no direct analogs to the scenario we consider in the Solar System.} It is unclear how much volatile content would be trapped in the rock, but the concentration could be much greater than the $\approx$0.02$\%$ volatile fraction inferred for Earth's bulk mantle \citep{Marty_2012}, given a sustained dayside magma ocean that can capture volatiles more efficiently \citep[e.g.][]{Boley_2023}. A plausible initial trapped volatile mass fraction could therefore be $\sim$1$\%$ of the mantle mass.
As a Solar system comparison, Saturn's moon Enceladus ($M_p\approx$ 1.81$\times$10$^{-5}M_\oplus$) undergoes sustained mass-loss driven by fractures of its south pole surface at a rate of 200 kg/s $\approx$10$^{-6}$ $M_\oplus$/Gyr \citep[see Table 1 of][]{Howett_2025}, releasing $\approx$0.5$\%$ of its total mass as primarily water vapor every 100 Myr, a comparable {\it fractional} mass loss rate our USP calculations would yield from the loss of all volatiles.


A second, more extreme scenario is one in which large-scale fracturing of a mass $M_{\rm fractured}$ reduces portions of the lithosphere to a fragmented, granular medium. If the characteristic fragment size $a_0$ and mean free path $\lambda$ becomes significantly smaller than the pressure scale height $H_p = P/(g\rho)\sim$0.001$R_\oplus$, the material can formally behave as a granular fluid over the planetary surface. With volume number density over a given hemisphere of $n \approx \frac{M_{\rm fractured}}{2\pi R_p^2 H_p} \frac{3}{4\pi a_0^3 \rho}$ and cross-section $\sigma_{\rm cross} \sim \pi a_0^2$, we estimate $\lambda \equiv 1/(\sqrt{2} n \sigma_{\rm cross}) \approx \frac{8\pi}{3\sqrt{2}} \frac{\rho R_p^2 H_p}{M_{\rm fractured}} a_0 \sim$0.01-0.1$a_0$. A representative limit on the ``particle" size required for fluid behavior is therefore $a_0 \lesssim$1\%$H_p\sim$100 m. 
Together with volatiles released from the interior, granular silicates would contribute to an escaping planetary outflow, with the depressurization of outer mantle layers of mass $M_{\rm fractured}$ driving  launch velocities estimated by applying Equations (\ref{eq:dP_dm}):

\begin{equation}
    \label{eq:v_launch}
    v_{\rm launch} \sim \sqrt{\frac{\Delta P}{\rho}} \sim \sqrt{\frac{M_{\rm fractured}}{2M_p}} v_{\rm esc},
\end{equation}
where $v_{\rm esc} \equiv \sqrt{\frac{2GM_p}{R_p}}$ is the surface escape velocity of the planet and $\Delta P \sim \frac{GM_p}{4\pi R_p^4} M_{\rm fractured}$ is the launch pressure. For the fractures of Earth-mass USPs reported in Section \ref{sec:results}, Equation (\ref{eq:v_launch}) gives launch $v_{\rm launch}$ values of $\sim 0.3 v_{\rm esc} \sim$3.3 km/s and $\sim 0.22-0.35v_{\rm esc} \sim$2.5-4.0 km/s for dayside and nightside fractures, respectively.
Based on these estimate launch speeds, a reasonable upper bound on the total lost mass in this scenario would be the $\sim$30\% of the entire fractured layers of the nightside mantle (i.e. $M_{\rm loss} \sim$0.03-0.08$M_\oplus$) which would sustain a much more massive silicate tail. 
While speculative, this scenario provides a plausible upper limit on the mass of surface material which could participate in Joule-driven mass-loss.\footnote{For reference, $\sim$5-10\% of solid particles ejected in the icy plumes of Enceladus ultimately escape the moon's gravitational influence \citep{Postberg_2018}, although the exact escape fraction in our scenario may substantially differ owing to different planetary mass, composition and outflow environment. }

\begin{figure*}
    \centering
    \includegraphics[width=\linewidth]{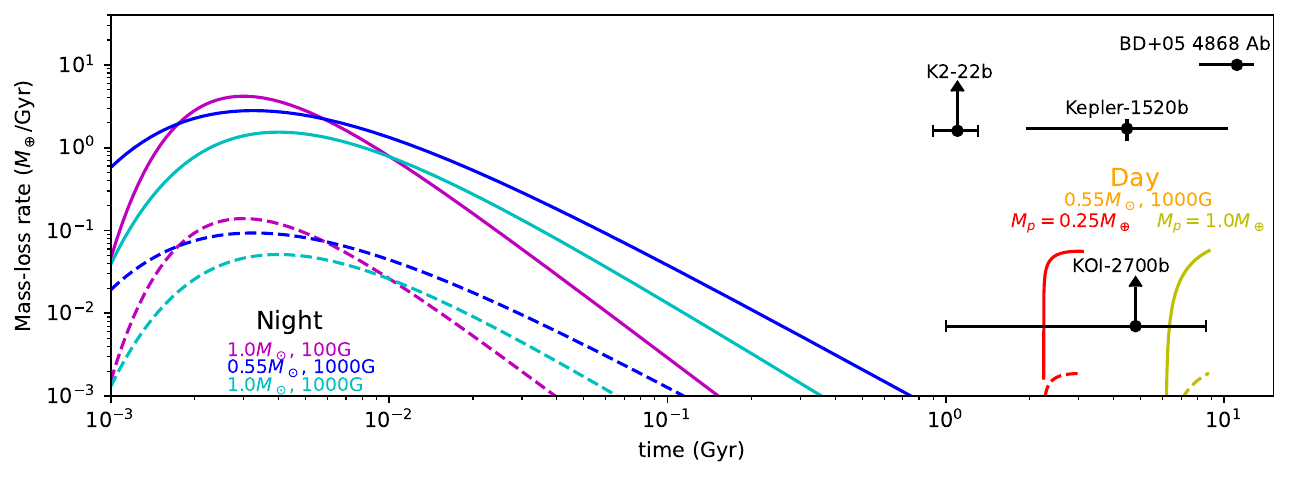}
    \caption{Estimated mass-loss rate from the predicted fracture of USPs undergoing Joule heating and magnetic drag, as a function of time. Predictions for Joule-driven nightside emission from Earth-mass planets with $(M_*, B_{\rm *0})=(M_\odot, 100{\rm \ G}),(0.55M_\odot, 1000{\rm \ G}),(M_\odot, 1000{\rm \ G})$
    models are shown in magenta, blue and cyan, respectively. Red and yellow curves indicate, for $M_p$=0.25 $M_\oplus$ and $M_p=M_\oplus$, respectively, the late emission from the fracture of the solid dayside surface of the $(M_*, B_{\rm *0})=(0.55M_\odot, 1000{\rm \ G})$ scenario due to increase stellar irradiation as the planet undergoes magnetic drag until it is tidally disrupted at its Roche limit. Mass-loss rates $\dot{M}_{\rm loss} \approx \Delta M_{\rm loss}/\Delta t$ were obtained by interpolating the increasing number of mass elements fractured $\Delta M_{\rm fractured}$ at different timesteps $\Delta t$. Solid curves indicate a catastrophic fracture for which a silicate mass of $M_{\rm loss} = 30\%M_{\rm fractured}$ is ejected, while dashed curves display a more conservative scenario, for which the fractured mantle is only depressurized and a volatile content of $M_{\rm loss} = 1\%M_{\rm fractured}$ is lost.
    As a comparison, black markers and error bars display the system ages of the known disintegrating planets Kepler-1520b, KOI-2700b, K2-22b and BD+05 4868 Ab taken from \citet{Morton_2016}, \citet{Burke_2014}, \citet{Gaidos_2023} and \citet{Gaia_2021}, respectively, and $\dot{M}_{\rm loss}$ values from \citet{van_Lieshout_2014}, \citet{van_Lieshout_2014}, \citet{Schlawin_2021},  and \citet{Hon_2025}, respectively.\footnote{\citet{Hon_2025} estimate a mass-loss rate of $\approx$10 $M_\oplus$/Gyr for BD+05 4868 Ab, for which an uncertainty range is not established.}
    Nightside mass loss is limited to the first $\sim$1 Gyr, reaching its peak rate at $\sim$1--10 Myr. The predicted dayside emission occurs at more evolved stage beyond $\sim$1 Gyr, in agreement with the age and inferred mass-loss rate (for silicate loss) of KOI-2700b.}
    \label{fig:volatiles_lost}
\end{figure*}

In Figure \ref{fig:volatiles_lost}, we estimate the planetary mass-loss rate $\dot{M}_{\rm loss} \sim \Delta M_{\rm loss}/\Delta t$ associated with each of these two scenarios and compare the prediction with the mass-loss rate of known disintegrating planets: Kepler-1520b \citep{Rappaport_2012}, KOI-2700b \citep{Rappaport_2014}, K2-22b \citep{Sanchis-Ojeda_2015} and BD+05 4868 Ab \citep{Hon_2025}. These 4 planets orbit stars of masses $M_* \approx$0.76$M_\odot$, 0.55$M_\odot$, 0.6$M_\odot$, 0.7$M_\odot$ within $P_p$ = 0.65 day, 0.91 day, 0.38 day, 1.27 day, respectively, within the parameter space for magnetic drag and Joule heating to be potentially relevant. 

As illustrated in Figure \ref{fig:volatiles_lost}, Joule heating of the nightside of USPs is unlikely to drive the mass-loss of the known disintegrating planets, due to the short timescales of the predicted mass-loss. By contrast, dayside mass-loss driven by increased radiation from magnetic orbital decay can sustain long-term mass-loss rates comparable to those inferred for the 4.8$\pm$3.8 Gyr old sub-Earth USP KOI-2700b \citep{Burke_2014,van_Lieshout_2014}, provided the host star had {\it initially} strong magnetic field strength. Alternative sources of disintegration, such as tidal effects, are a more plausible explanation for Kepler-1520b, K2-22b \citep{Sanchis-Ojeda_2015} and BD+05 4868 Ab \citep{Hon_2025}.

We note that the inferred masses of these 4 disintegrating planets are lower ($\sim$0.01-0.1$M_\oplus$) than the $M_p = M_\oplus$ value used in this work. We repeat our calculations for initial planetary masses $M_p=[0.05,0.1,0.25,0.5,1.0]M_\oplus$ and $B_{\rm *0}$=1000 G finding nightside fractures of $M_{\rm fractured} \approx [0.016,033,0.08,0.10,0.15]M_\oplus$, that is $\approx [96,99,100,0.60,0.45]\%$ of the total nightside mantle mass. 
The EMF is determined by the size of the planet which is only weakly dependent on the planet mass. With similar level of Joule heating, the lower mass body is more susceptible to more extensive fracture by fractional mass. Nevertheless, nightside fractures occur at early times and irrelevant to present-day disintegrating planets. We find that $M_p \gtrsim 0.25 M_\oplus$ is required to trigger sufficient magnetic orbital decay to initiate dayside fractures. 


We now consider the fate of the released material. If a substantial fraction of the fractured material remains gravitationally bound rather than escaping the system, the resulting volatile release could contribute directly to the formation of secondary atmosphere of volcanic origin. For example, the close-in sub-Earth L 98-59 b ($R_p$=0.85 $R_\oplus$, $P_p$=2.25 day) has been identified as a candidate for a volcanically generated atmosphere \citep{Bello-Arufe_2025}. Within the framework considered here, L 98-59 b's orbit around its M-dwarf host ($M_*\approx$0.3 $M_\odot$) would be sub-Alfvénic if the star sustains surface magnetic field intensities $\gtrsim$60 G, but we have shown in Section \ref{sec:results} that such a planet orbiting an M dwarf would be too cold and electrically resistive ($\mathcal{R}_p = \mathcal{R}_{\rm tot} \gtrsim$10$^5$ Ohm) for Joule heating to take place in the interior in the absence of additional heating sources. So we rule out Joule heating alone as the source of L 98-59 b's atmosphere.

If instead the material is mostly ejected, it may form an optically thick tail capable of producing detectable absorption of stellar light over the typical ages of Kepler systems \citep[$\sim$5 Gyr, ][]{McDonald_2019}.

Our analysis follows a similar approach to that of \citet{Savignac_2026}, who investigated whether material released during the mergers of proto-Earth embryos could accumulate into a long-lived gaseous torus.
In our scenario, the lost mass (either volatiles or silicates) would form a trailing cloud that follows the planet, diffusing away on a characteristic timescale 
\begin{equation}
    t_{\rm diff} \equiv \frac{\delta l^2}{\nu},
\end{equation}
where $\nu$ is the kinematic viscosity of the material. Here, $\delta l$ is the initial width of the tail, which is well estimated by $\delta l \sim v_{\rm esc}/\Omega_p$, where $v_{\rm esc} = 11.2 {\rm \ km/s}$ is for an Earth-mass planet.
The viscosity can be expressed as $\nu \sim v_{\rm ej} \lambda_{\rm ej} /3$, where $v_{\rm ej}$ and $\lambda_{\rm ej} \equiv 1/(\sqrt{2} n_{\rm tail} \sigma_{\rm cross})$ are the mean speed and mean free path of the ejected medium, respectively, the latter set by the number density $n_{\rm tail}$ of the tail and the collisional cross-section $\sigma_{\rm cross}$. An approximate estimate of $n_{\rm tail} \approx \frac{M_{\rm loss}}{2\pi^2 a_p \delta l^2 m_p}$, where $m_p$ is the average mass of individual particles is obtained by assuming that the lost mass is smeared into a torus of uniform density $n_{\rm tail}$ and width $\delta l$ along the planet's orbit.
Further assuming that the fraction of the material released from the surface which escapes does so at speed $v_{\rm ej} \sim v_{\rm esc}$ yields:
\begin{equation}
    t_{\rm diff} \sim \frac{3}{\sqrt{2}\pi^2} \frac{M_{\rm loss}}{  m_p} \frac{\sigma_{\rm cross}}{ a_p  v_{\rm esc}}.
\end{equation}

For the case of a mass $M_{\rm loss}$$\sim$0.001-0.0025$M_\oplus$ of entrapped volatiles ($m_p \sim$10$m_H$) being released with molecular cross-section $\sigma_{\rm cross} \sim \sigma_{\rm SO_2} \approx$0.6 nm$^2$, we find $t_{\rm diff} \sim$40-110 Myr. This timescale is comparable to the release time of the material on the night side shown in Figure \ref{fig:volatiles_lost} and consequently ensures a steady tail as it is being resupplied over $\sim$100 Myr of evolution. However, for the extreme scenario where a mass $M_{\rm loss}$$\sim$0.03-0.08$M_\oplus$ of granular silicate dust ($m_p\sim \frac{4\pi a_0^3}{3}\rho$) is lost, we assume a dust grain size $a_0 \sim$1 $\mu$m and obtain $t_{\rm diff} \sim$0.009-0.023 Myr. While the estimated dust diffusion is much shorter, it is done assuming pure granular outflow. In the presence of gas, aerodynamic drag and coupling 
could prolong the stay of rocky material within the torus.

To subsist, the tail must be safeguarded from the ram pressure exerted from the stellar wind. Simplifying again the tail as a torus of width $\delta l$ along the planetary orbit, stellar wind exerts an outward acceleration of
\begin{equation}
    a_{\rm ram} \sim \frac{2\pi a_p \delta l }{M_{\rm loss}}  \frac{\rho_i v_w^2}{2}\sim \frac{v_{\rm esc} v_w\dot{M}_w}{4 v_KM_{\rm loss}}
\end{equation}
on the ejected material.
Consequently, over a single orbit, the radial velocity of the tail would have grown relative to the Keplerian local velocity by
\begin{equation}
    \label{eq:dv_vK}
    \frac{\Delta v_{\rm ram}}{v_K} \sim \frac{2\pi }{ \Omega_p} \frac{a_{\rm ram}}{v_K} \sim \frac{\pi }{ 2} \frac{v_{\rm esc} v_w}{v_K^2} \frac{\dot{M}_w}{ M_{\rm loss}\Omega_p}.
\end{equation}
For an orbit of 1 day around a solar mass star and using the previously adopted stellar wind parameters, the relative increment is 
\begin{equation}
    \label{eq:dv_vK_number}
    \frac{\Delta v_{\rm ram}}{v_K} \sim 4.2 \times 10^{-11}  \Big( \frac{0.1M_\oplus}{M_{\rm loss}} \Big),
\end{equation}
implying the tail is not dynamically expelled from the system as the planet orbits. 
The lack of radial expulsion of the material in spite of the close proximity to the star is because 
the projected area of the torus exposed to the stellar wind shrinks with shorter orbital period ($a_p \delta l \propto P_p^{5/3}$) while the increase in dynamical pressure scales as $\rho_i v_w^2 \propto a_p^{-2} \propto P_p^{-4/3}$.


We conclude from our estimations that the expected tail from Joule-driven mass-loss would be safeguarded from dynamical pressure, but it would be too short-lived ($\lesssim$100 Myr) to be detectable in the average Kepler system, diffusing away when its supply is exhausted. Nevertheless, the released material may still be observable in young systems through e.g., dipper stars or exozodiacal light.

We first estimate the expected obscuration depth of the tail. For the simple approximation of a uniform torus of radius $a_p$, width $\delta l$ and uniform density $n_{\rm tail}$, the optical depth of a tail of volatiles is  
\begin{equation}
    \tau_\lambda \approx n_{\rm tail} \sigma_\lambda \delta l     \sim \frac{1}{2\pi^2}\frac{M_{\rm loss}}{m_p} \frac{\sigma_\lambda \Omega_p}{a_p v_{\rm esc}},
\end{equation}
where $\sigma_\lambda$ is the cross-section per particle at wavelength $\lambda$. 
Assuming a thin SO$_2$ tail in the conservative fracture scenario with $M_{\rm loss}\sim$0.001-0.0025$M_\oplus$, typical broadband infrared cross-sections are $\sigma_{\rm IR} \sim$10$^{-23}$-$10^{-20}$ cm$^2$ \citep[see Figure 11 of][]{Underwood_2016}. This results in an optical depth $\tau_{\rm IR}\sim$40-100,000.
We would therefore expect an optically thick tail with relative 
obscuration
depth
\begin{equation}
    \Delta D_{\rm IR} \sim \frac{R_* \delta l}{\pi R_*^2} \sim \frac{v_{\rm esc}}{ \pi R_*\Omega_p},
\end{equation}
which, for an Earth-mass planet at 1 day around a solar-mass star, yields $\Delta D_{\rm IR} \sim$5-10$\%$.

For the extreme scenario of a $M_{\rm loss}\sim$0.03-0.08$M_\oplus$ tail of silicate dust (e.g. MgSiO$_3$), the optical depth is instead set by the dust opacity $\kappa$ and the surface density of the torus:
\begin{equation}
    \tau_\lambda \approx \frac{\kappa M_{\rm loss} \Omega_p}{2\pi a_p v_{\rm esc}}.
\end{equation}
With an assumed dust grain cross-section of $\sigma_{\rm cross} \sim$1 $\mu$m$^2$ (thus a grain size $a_0\sim$1 $\mu$m) and an approximate silicate volume density of $\rho \sim$3 gcm$^{-3}$, a crude estimate of the opacity is $\kappa \sim \frac{3}{4\pi \rho a_0} \sim$750 cm$^2$g$^{-1}$. This yields an optical depth of $\sim$4-12$\times$10$^6$ and therefore a similar prediction of $\Delta D_{\rm IR} \sim$5-10$\%$.

The predicted obscuration depths are significant and would be well detectable by
ground and space-based instruments alike
and are comparable to those observed for dipper stars. Dipper stars are a class of young stars in star-forming regions that exhibit irregular brightness decreases of $\approx$10-50$\%$ lasting from hours to days \citep{Bodman_2017,Kerr_2021,Capistrant_2022}. The canonical interpretation attributes these dips to obscuration
from dust material from the inner edge of the protoplanetary disk, which is brought to the stellar surface along the stellar magnetosphere and corotating with the star.
However, a subset of dipper stars appears to have ages exceeding $10 {\rm \ Myr}$, comparable or even exceeding the maximal expected lifetime of protoplanetary disks \citep{Mamajek_2009,Alexander_2014,Michel_2021}. In such systems, a sustained opaque tail from a disintegrating planet may provide an alternative source of obscuration. 

Disintegrating USPs may also be a source of exozodiacal light. Exozodiacal light consists of dust grains in the innermost regions around $\approx$12-25\% of main-sequence stars, scattering stellar light and re-emitting it as excess optical and infrared emission \citep{Absil_2021}. No single model is able to self-consistently explain the presence of the dust \citep[see][for a review]{Ertel_2025}. The sub-micron-sized grains inferred from near-infrared observations are smaller than the expected radiation-pressure blowout size, and the dust is also expected to rapidly sublimate.
A continuous source of replenishment is therefore the most promising explanation, which can be provided by the Joule-driven mass-loss sustained over $\lesssim$100 Myr displayed in Figure \ref{fig:volatiles_lost}.
If there were volatile locked in the interior of these low-mass USPs, the mass-loss would supply a mixture of gas and dust.
Shielding against radiative effects by gas 
may help prevent the rapid removal of small grains.
We further note that exozodiacal features are more prevalent for younger systems \citep[$\sim$40\% of $\lesssim$30 Myr stellar systems, see Figure 7 of][]{Ertel_2025}, also consistent with the Joule-driven mass loss being active for younger systems. However, with significantly lower occurrence rates \citep[$\approx$0.5-1\% around FGK stars, see Figure 7 of][]{Dattilo_2023}, low-mass USPs are unlikely to account for the entire exozodiacal population---although it is possible that the actual USP progenitor was more abundant and what we are currently observing as USPs are those that survived. Regardless, disintegrating USPs may represent a previously unrecognized source of exozodiacal material. Conversely, the dense exozodiacal dust cloud emitted from disintegration could obscure some close-in planets, which can additionally contribute to artificially lowering the occurrence rate of USPs.

\subsection{Induced eccentricities}
\label{subsec:induced_eccentricities}

Beyond generating a trailing cloud, sustained asymmetric mass-loss on the nightside can also influence the planet’s orbital dynamics. Preferential mass-loss would exert a recoil, analogous to a rocket effect, imparting a net momentum kick on the planet pointing towards the star, with radial velocity $\Delta v_{\rm kick} \equiv M_{\rm loss} v_{\rm esc}/M_p$. Over the release timescale of $\lesssim$100 Myr, the 1 day orbit of USPs could be excited with induced eccentricity 
\begin{equation}
\label{eq:e_expected}
    e \sim \frac{\Delta v_{\rm kick}}{v_K} \sim  \frac{M_{\rm loss} }{M_p}\frac{v_{\rm esc}}{v_K} \sim 0.005\Big( \frac{M_{\rm loss}}{0.1 M_\oplus}\Big).
\end{equation}

We have so far ignored tidal heating, assuming purely circular orbits due to short circularization timescales. However, the induced eccentricities of Equation (\ref{eq:e_expected}) may lead to strong tidal interactions. We estimate the tidal heating rate 
\begin{equation}
    \mathcal{P}_{\rm tides} \approx \frac{GM_*^2 R_p^5}{a_p^6}\frac{2 \pi e^2}{P_p Q'_p}, 
\end{equation}
to be delivered to the interior, where $Q_p'$ is the effective tidal quality factor of the planet with typical values of $\sim$200 for rocky planets.\footnote{We compute the tidal quality factor $Q_p = -\frac{\mid k_2\mid}{\mathcal{J}(k_2)}$ and $Q_p' \equiv \frac{3}{2} \frac{Q_p}{\mid k_2 \mid}$ from the complex Love number $k_2$,  obtained by solving the viscoelastic deformation equations of \citet[][Section 1.4]{Sabadini_2016}. This approach assumes near-spherical symmetry and is therefore reasonable while the dayside and nightside density profiles remain similar, but breaks down for a fractured USP undergoing asymmetric mass-loss.} For a solar-mass host, we find

\begin{equation}
    \mathcal{P}_{\rm tides} \approx 1.6\times 10^{21}{ \rm \ W} \Big( \frac{R_p}{R_\oplus} \Big)^5 \Big( \frac{P_p}{1 \ \rm day} \Big)^{-5}  \Big(\frac{Q_p'}{200}\Big)^{-1} e^2.
\end{equation}
For a planet with a $M_{\rm loss}\sim$0.1-0.25$M_\oplus$ tail of silicates and an induced eccentricity of $e\sim$0.005-0.013, a power of $\sim$10$^{16}$-10$^{17}$ W would be delivered to the planet. For the volatile tail case with 100$\times$ smaller induced eccentricity, the tidal heating rate is $\sim$$10^{12}-10^{13}$ W. Note that $\mathcal{P}_{\rm tides}$ depends strongly on $R_p$ and could decrease by $\approx$50-82$\%$ as the nightside outer layers are potentially lost, decreasing the mean planetary radius by $\approx$4-13$\%$.

If distributed uniformly through the interior, a specific tidal heating rate of $\sim$$10^{-12}-10^{-8}$ W/kg could be delivered to the silicate mantle, comparable to the interior cooling and Joule heating rates reported in our calculations. Consequently, the feedback loop between the orbital kicks caused by mass-loss and the induced tidal heating would need to be more carefully considered in future work to realistically model the end stages of disintegrating USPs. \citet{Herath_2026} simulated the coupled tidal heating and orbital decay mechanisms to explain the inward migration of seven lava planets to their current orbits. However, the impact of magnetic drag and Joule heating has yet to be included in such studies. Interestingly, \citet{Herath_2026} were not able to explain the migration of GJ 367b, a sub-Earth with $P_p = 7.7$ hr in the prime regime for strong magnetic star-planet interactions.

In a future follow-up studies, we plan to further resolve the orbital evolution of USPs undergoing Joule heating with dynamical simulations, and resolve the tidal response profile of the planet to assess how the induced tidal heating would be delivered to the mantle.
Realistically following the long-term dynamical fate of Joule heated planets undergoing asymmetric mass-loss would improve the accuracy of predictions regarding their ultimate fate---whether they will be destroyed, by how much, and where they may park if they survive---along with observational implications of their debris.

\section{Summary and conclusion}
\label{sec:Conclusion}

In this work, we presented a theoretical framework to self-consistently study the role of magnetic star-planet interactions in shaping the orbital and thermal evolution of USPs. 
We treated the simplified case of planets with no intrinsic magnetic fields with orbits perpendicularly aligned with the stellar magnetic moment of their host with purely dipolar magnetic fields.
With the use of the phase-dependent PALEOS model of \citet{Attia_2026} and by building complementary EOS grids for transport properties, we accurately tracked the interior cooling and Joule heating of tidally locked rocky USPs and resolved their hemispherically symmetric temperature and electrical conductivity profiles.

Applying our model to Earth-mass USPs, we found that magnetic drag and Joule heating become significant around stars that are $\gtrsim$0.55$M_\odot$ and hosting surface magnetic fields of order $\gtrsim$100 G. For weaker stellar fields, the interaction remains super-Alfvénic and no steady coupling is established. Around lower-mass stars, the comparatively cold planetary interiors act as electrical insulators, severely limiting current flow and reducing the efficiency of magnetic dissipation.  

For systems that do become strongly coupled, Joule heating drives the interior toward a long-term thermal equilibrium characterized by temperatures of $\sim$1200 K and electrical conductivities of $\sim$0.001 S/m. When thermal cooling is self-consistently included, we find that the net heating in planets do not overcome their self-gravity; instead, 
a stable thermal state is sustained over Gyr timescales or until magnetic drag brings the planet to its death at the Roche limit.

Nevertheless, the thermal stresses delivered can drastically fracture the solid nightside surface. Such fractures may drive volatile release and/or the ejection of silicate material from the surface. Resulting mass-loss rates can be significant enough to be comparable to those inferred for known disintegrating planets. The leftover material may form a torus, potentially producing observable signatures such as the strong transit depths observed for dipper stars or exozodiacal light.
Magnetic star-planet interactions may present a previously unrecognized driver of disintegrating rocky USPs.

Our study represents a significant step toward a complete understanding of these mechanisms, but is subject to some caveats that merit future investigations. The treatment of fracture is necessarily simplified.
Future work would benefit from further coupling geomechanical models to resolve the stress distribution and absorption for more accurate accounting of the potential mass loss. Likewise, dynamical effects introduced by asymmetric mass-loss, such as alteration to the planet's moment of inertia and tidal heating from induced eccentricities, warrant careful consideration.

Despite these uncertainties, our results demonstrate that magnetic star-planet interactions can profoundly influence the long-term evolution of rocky USPs, both their interior and orbits, highlighting the need to better characterize and understand the stellar magnetic field and its interaction with the orbiting planets, both theoretically and observationally.

\section*{Data Availability} 

The transport-property grids and source code used in this work are publicly available at \url{https://github.com/vincentsavignac/USP_evolution}.

\begin{acknowledgments}
The anonymous referee provided a report that helped improve the manuscript.
We thank Saul Rappaport, Adam Burgasser, Catherine Constable, Eitan Rapaport, and David Stegman for useful discussions. We further thank James Owen for some of the initial discussions and questions. V.S. acknowledges support by the Natural Sciences and Engineering Research Council of Canada (NSERC) Postgraduate Scholarship – Doctoral (PGS D). E.J.L. was supported by NSF Research grant 2509275. 
This research was enabled in part by support provided by Calcul Québec (\url{https://www.calculquebec.ca/}) and the Digital Research Alliance of Canada (\url{https://www.alliancecan.ca/}).
\end{acknowledgments}

\begin{contribution}

VS carried out all the calculations and drafted the writing. EJL provided the scientific supervision, reviewed and edited the manuscript.


\end{contribution}




\bibliography{References}{}
\bibliographystyle{aasjournalv7}



\end{document}